\documentclass[11pt]{article}

\usepackage{amsthm,amsmath,indentfirst,amssymb}
\usepackage{hyperref}
\usepackage{cleveref}
\usepackage{url}
\usepackage{soul}
\usepackage{caption}
\usepackage{subcaption}
\usepackage{wrapfig}
\usepackage{enumitem}
\usepackage{xspace}
\usepackage{xcolor}
\usepackage[vlined,linesnumbered,ruled]{algorithm2e}
\usepackage{algorithmic}

\usepackage{tikz,ifthen,calc}
\usetikzlibrary{positioning, fit}
\usetikzlibrary{arrows.meta}
\usetikzlibrary{positioning}
\usetikzlibrary{shapes}
\usetikzlibrary{shapes.symbols,patterns}
\usetikzlibrary{calc,through,backgrounds}
\usetikzlibrary{decorations.pathreplacing,calligraphy}
\usetikzlibrary{plotmarks}

\usepackage{fullpage}
\parskip=\smallskipamount
\definecolor{darkblue}{RGB}{10, 0, 250}
\definecolor{chatlightgreen}{RGB}{220, 255, 220}
\soulregister\ref7
\soulregister\eqref7
\soulregister\Cref7

\newtheorem{lemma}{Lemma}[section]
\newtheorem{theorem}[lemma]{Theorem}

\newtheorem{observation}[lemma]{Observation}

\crefname{observation}{observation}{observations}
\Crefname{observation}{Observation}{Observations}
\Crefname{algorithm}{Algorithm}{Algorithms}
\crefname{algocf}{algorithm}{algorithms}
\Crefname{algocf}{Algorithm}{Algorithms}

\newcommand{\set}[1]{\left\{ #1 \right\}}

\long\def\comment #1\commentend{}
\long\def\commabs #1\commabsend{}
\long\def\commful #1\commfulend{#1}

\def\AUG{\mbox{\sf CC}^{aug}}

\def\cG{\mathcal{G}}

\def\cV{\mathcal{V}}
\def\CC{\text{\sf CC}}
\def\BASE{\text{\sf CC}^{base}}
\def\pQ{Q}
\def\Ext{\mbox{\sf CC}^{ext}}
\def\Extu{\mbox{\sf CC}^{u}}
\def\Extv{\mbox{\sf CC}^{v}}
\def\Vext{\cV^{ext}}
\def\Vbase{\cV^{base}}
\def\Vaug{\cV^{aug}}
\def\Star{\mbox{\tt star}}
\def\Fuse{\mbox{\tt Fuse}}
\def\comp{\cup}

\def\inline#1:{\par\vskip 7pt\noindent{\bf #1:}\hskip 10pt}
\def\dnsinline#1:{\par\vskip -7pt\noindent{\bf #1:}\hskip 10pt}
\def\dnsitem{\vspace{-3pt}\item}

\def\ExponentialAlgo{\mbox{\sf Search\_All}}
\def\ExtendPinpoint{\mbox{\sf Extend\&Pinpoint}}
\def\PolynomialAlgo{\mbox{\sf Tree\_Realization}}
\def\TwoSat{\mbox{\sf 2SAT}}
\def\TestAug{\mbox{\sf Test\_Aug}}

\newcommand{\distr}{\textsc{Distance Realization}\xspace}
\newcommand{\dist}{\text{dist}\xspace}
\newcommand{\twosat}{\text{2SAT}\xspace}

\newcommand{\DR}{\mbox{\sf DR}}
\newcommand{\DRR}{\mbox{\sf DRR}}
\newcommand{\TrangeR}{\mbox{\sf DRR}_{\mbox{\scriptsize tree}}}
\newcommand{\TrangeRtwo}{\mbox{\sf DRR}_{\mbox{\scriptsize tree}}(2)}
\newcommand{\Twin}{\text{Twin}}

\def\inline#1:{\par\vskip 3pt\noindent{\bf #1:}\hskip 10pt}
\def\midinline#1:{\par\noindent{\bf #1:}\hskip 10pt}
\def\dnsinline#1:{\par\vskip -7pt\noindent{\bf #1:}\hskip 10pt}

\title{\textbf{Distance 2-Range Realization by Trees}}%
\author{
Amotz Bar-Noy
\thanks{Graduate Center, City University of New York, NY 10016, USA.
{\tt\small amotz@sci.brooklyn.cuny.edu}}
\and
Igor Kalinichev%
\thanks{Department of Computer Science and Applied Mathematics,
	The Weizmann Institute of Science, Rehovot 76100, Israel.
{\tt\small \{igor.kalinichev,david.peleg\}@weizmann.ac.il}}
\and
David Peleg\footnotemark[2] 
\and
Yingli Ran%
\thanks{School of Mathematics,
	Zhejiang Normal University, Jinhua 321000, China.
{\tt\small ranyingli@zjnu.edu.cn}}
\and
Dror Rawitz%
\thanks{Faculty of Engineering, Bar Ilan University, Ramat-Gan 52900, Israel.
{\tt\small dror.rawitz@biu.ac.il}}
}

\begin{document}

\maketitle

\begin{abstract}
The problem of \textsc{Distance Range Realization by Trees} requires, 
given an $n\times n$ distance matrix $M=\{[m_{i,j}^{-}, m_{i,j}^{+}]\}_{i,j}$ 
such that $m_{i,j}^{-}, m_{i,j}^{+}\in \mathbb{N}$ and $m_{i,j}^{-} \le m_{i,j}^{+}$ for $1\leq i<j\leq n$, 
to find an unweighted tree $T$ such that $m_{i,j}^{-}\leq \dist_T(i,j)\leq m_{i,j}^{+}$, for every $i<j$, 
or to decide that no such tree exists. 
The matrix $M$ is called an \emph{$r$-range distance matrix} if $m_{i,j}^{+}-m_{i,j}^{-}\leq r-1$,
for any $1\leq i<j\leq n$. 
It is known that for $r$-range distance matrices, \textsc{Distance Range Realization by Trees} 
is NP-hard for $r\geq 3$ and polynomial-time solvable for $r=1$. 
This paper closes the gap, showing that the problem is polynomial-time solvable for $r=2$,
albeit by a considerably more involved algorithm than for $r=1$.
\end{abstract}

%\clearpage
%%%%%%%%%%%%%%%%%%%%%%%
\section{Introduction}

The \textsc{Distance Realization} ($\DR$) problem, introduced by Hakimi and Yau
nearly six decades ago~\cite{HakimiYau1965}, is defined as follows.
Given $n\geq 2$ and an $n\times n$ \emph{distance matrix}, namely, 
%the collection 
$M=\{m_{i,j}\}_{1\leq i<j\leq n}$ such that $m_{i,j}\in \mathbb{N}$, the goal is to
find a graph $G$ such that $\dist_G(i,j)=m_{i,j}$, for every $i < j$,
(where $\dist_G(i,j)$ denotes the distance between $i$ and $j$ in $G$),
or to decide that no such graph exists.
In the unweighted version, every edge in the realizing graph $G$ has weight 1,
and in the weighted version each edge in $G$ has an arbitrary integer weight.
This problem has applications in a wide variety of settings. For instance, it can arise in scientific settings where the distances are based on measurements taken from some natural network whose structure is unknown and the goal is to identify the structure of the network and create a model for it.
Classical examples of the latter are the reconstruction of phylogenetic trees from estimated evolutionary distances between
species~{\cite{BS13,Buneman1971,CaminSokal1965,Felsenstein1981,Fitch1971,Gontier11,Hennig66,KS71,SB09,SempleSteel2003,SO90}}, and the field of discrete tomography and microscopic image reconstruction (see, e.g.,~\cite{alpers2017reconstructing,alpers2018dynamic,alpers2018double,BBLPR19,battaglino2013decomposition,FN07,frosini2008scanning,gritzmann2011uniqueness,herman2012discrete,nivat2002sous})
Another relevant setting is that of network design, where the distance requirements arise from user-defined specifications.
Polynomial time algorithms for computing a graph realization for both
the unweighted and weighted versions of the problem are presented in \cite{HakimiYau1965}.

In certain contexts, precise distance constraints might be too restrictive, and the input is specified in a relaxed way. This leads to a generalized variant of $\DR$, called the \textsc{Distance Range Realization} ($\DRR$) problem (cf.~\cite{Rubei2016,TamuraEtAl1993}), where the distance requirements are relaxed: given $M=\{[m_{i,j}^{-}, m_{i,j}^{+}]\}_{1\leq i<j\leq n}$ such that 
$m_{i,j}^{-}, m_{i,j}^{+}\in \mathbb{N}$ and $m_{i,j}^{-} \le m_{i,j}^{+}$ for 
%$i < j$,
$1\leq i < j\leq n$,
the goal is to find a graph $G$ such that
$m_{i,j}^{-}\leq \dist_G(i,j)\leq m_{i,j}^{+}$,
for every $i < j$.
Without loss of generality, $m_{i,j}^- \geq 1$
for every $i < j$. We say that $M$ is an \emph{$r$-range} distance matrix if every range consists of at most $r$ permissible integers, i.e.,
$m_{i,j}^+ - m_{i,j}^- \le r-1$ for every $i < j$.
The resulting problem is denoted $\DRR(r)$.

The $\DR$ and $\DRR$ problems have been studied also under the additional constraint that the realizing graph $G$ must belong to some specific graph family $\cG$.
The unweighted distance range realization problem was shown to be NP-hard for general graphs, 
as well as for the case where the realizing graph must be bipartite or a tree~\cite{BPPR23}, 
and minimum deviation variants were studied in~\cite{BPPRR26}.
Here, we consider realizations by unweighted trees, and denote the problem by $\TrangeR$.

A closely related problem arises in distance-based phylogenetic reconstruction. 
Since evolutionary distances are estimated from data, one may specify a range of plausible values for each pair of species and ask whether a single weighted tree realizes all these ranges simultaneously~{\cite{FKW95}}. 
In this setting the species label the leaves, and the tree may contain additional vertices representing unobserved ancestors. 
In $\TrangeR$, every edge has unit length and the entire vertex set is prescribed. Both requirements have a natural interpretation in the related setting of transmission trees, where vertices represent cases and edges represent direct transmissions. 
Genomic data and sampling times can help estimate the number of transmissions separating two cases~{\cite{StimsonEtAl2019}}. 
Suppose that all cases in a transmission tree are known and that these estimates are summarized by integer intervals. 
Disregarding the direction of transmission, deciding whether the intervals are jointly consistent with some transmission tree is then an instance of $\TrangeR$.

A key question related to $\TrangeR$ involves pinpointing the values of $r$ for which the unweighted distance $r$-range realization problem $\TrangeR(r)$ is solvable.
The (relatively straightforward) hardness result stated in \cite{BPPR22}
implies the hardness of distance \emph{3-range} realization by trees.
In contrast, the distance \emph{1-range} realization problem
by unweighted trees is trivially polynomial-time solvable
(see \cite{HakimiYau1965}).
Hence, the only range left open is $r=2$. 
The current paper closes the gap, resolving the status of distance \emph{2-range} realization by trees, $\TrangeRtwo$, by presenting a polynomial-time algorithm for it. 

While this problem is merely ``one remaining case," we argue that it is the most interesting and informative case of the problem.
Indeed, problem cases residing on the border between the polynomial and the NP-hard regimes are precisely where some of the most fascinating "battles" of the field of algorithms currently take place, 
and where the required techniques are the most sophisticated and interesting.
Our case exhibits the same behavior: whereas the cases of $r\ge 3$ and $r=1$ proved to be relatively simple, 
the remaining case of $r=2$ turned out to be rather challenging.

%dror{I added the next paragraph here, since it makes the remaining case even more interesting}

Note that in contrast, the more general version of the problem where $D_{i,j}$ is a \emph{set} of possible distances, rather than a contiguous range, was shown in~\cite{BPPR24} to be NP-hard even if the maximum size of a set is $2$.

The algorithm is based on the construction of compatible subtrees from maximal cliques of the graph of potential tree edges. The cliques are processed one by one. 
The main structural ingredient underlying our algorithm is the treatment of those cliques 
that might cause exponential growth. 
Each such clique creates two possible alternative continuations. The naive solution of keeping both alternatives alive for later, as two feasible options, unfortunately leads to an exponential explosion of the search space. Instead, we employ the following approach. Under each of the two continuations, the algorithm attempts to \emph{extend} the subtree constructed so far, to the extent possible, while preserving validity (with respect to the given distance constraints). Careful analysis of the structural properties of these extensions reveals that this attempt results in exactly one of two outcomes: either it eliminates one of the two alternatives entirely 
(which is to our advantage), 
or it leaves both alternatives alive, but with \emph{exactly one} feasible extension for each of them.
In the latter case, this bounded two-way ambiguity can be deferred to the end of the execution without causing exponential growth. 
The deferred choices are stored until the final step of the algorithm, where they are subsequently reduced to pairwise compatibility constraints. The constraints are then resolved by $2$-SAT-based procedure. An interactive demo of the algorithm can be found online in~{\cite{Demo26}}.
%dror{This is a somewhat cryptic. Can we add more information?}
%igor{I merged a paragraph from the conclusion. It is very hard to summarize such complicated algorithm in one paragraph without relevant notation, so maybe we should just remove the paragraph.}
%dror{Looks good.}

%%%%%%%%%%%%%%%%%%%%%%%%%%%%%
\paragraph*{Related Work.}
%\label{subsec:related-work}

%Historically, realization problems were studied mostly in the discrete math community, focusing on combinatorial characterizations of realizable instances.
Realization problems were studied extensively since the fifties, cf.
\cite{choudum86,EG60,hakimi62,havel55,K57,O70,SH91,U60,W99} or the surveys \cite{TCC88-I,TCC88-II,TCC88-III}.
%It is only recently that various realization problems, and particularly approximation and relaxation aspects, attracted the attention of the algorithms community. ADD REFERENCES.
Applications of realization problems to network design, randomized algorithms, social networks, and chemical networks, 
were studied as well, cf.~\cite{BD11,Cloteaux16,EGT14,MV02,Tatsuya2013}.

\distr was first considered by Hakimi and Yau~\cite{HakimiYau1965}.
The case where weights can be negative was studied in~\cite{PH72}.
It was also studied with \emph{distance ranges}, i.e., where an entry in the given matrix $D$ consists of a pair $[D^-_{i,j},D^+_{i,j}]$, and the realizing graph $G$ must satisfy $D^-_{i,j} \le \dist_G(i,j) \le D^+_{i,j}$, for every $i<j$~\cite{TamuraEtAl1993,Rubei2016,BPPR24}.
%
%A more general version of the problem, where $D_{i,j}$
%%%%%, for each pair $i$ and $j$,
%is a \emph{set} of possible distances 
%%%%instead of a contiguous range,
%was considered in~\cite{BPPR24}.
%%%%where it was shown that $\TrangeR$ is NP-hard even if the maximum size of a set is $2$.
% 
The optimization problem where given a matrix $D$, the goal is to find a weighted graph $(G,w)$ that realizes $D$ as closely as possible, was studied in~\cite{BPPRR26}.

Distance-based reconstruction of phylogenetic trees has been studied extensively from both combinatorial and statistical perspectives \cite{SempleSteel2003,Felsenstein2004}. Buneman's four-point condition~{\cite{Buneman1971}} characterizes tree metrics. For inexact data, one line of work studies how much error a reconstruction algorithm can tolerate. For example, Atteson~{\cite{Atteson1999}} showed that neighbor joining~{\cite{SaitouNei1987}} recovers the topology of a positively weighted binary tree if every estimated distance differs from its true value by less than half the shortest edge length. A second line of work asks how closely a tree metric can fit the given data. 
%Agarwala et al. 
Approximation algorithms for minimizing the maximum absolute error were studied in~{\cite{AgarwalaEtAl1999}}.

Particularly relevant here, Farach, Kannan and Warnow~{\cite{FKW95}} proved that deciding whether an additive distance matrix satisfies prescribed entrywise lower and upper bounds is NP-complete, whereas the corresponding problem for ultrametric matrices is solvable in polynomial time. Their hardness result concerns weighted trees with possible additional internal vertices and does not settle the complexity of realization by unweighted trees on a prescribed vertex set, studied here.

\section{Preliminaries}

\paragraph*{The setting.}
Given a graph $G = (V,E)$ and $X, Y \subseteq V$, denote $E[X, Y] = \{(x, y) \in E \mid x \in X, ~y \in Y\}$.
A \emph{subgraph} of $G$ is 
a graph $H = (V',E')$ such that $V' \subseteq V$ and $E' \subseteq E \cap (V' \times V')$. 
$H$ is called an \emph{induced subgraph} if $E' = E \cap (V' \times V')$.
In this case $H$ is denoted by $G[V']$.

For $n\geq 2$, a \emph{distance 2-range matrix} $M= \{[m^-_{i,j},m^+_{i,j}]\}_{1\leq i<j\leq n}$ consists 
of integer intervals that satisfy 
% \begin{equation}
% \label{eq:width-constraints}
% 1\leq m^-_{i,j} \leq m^+_{i,j} \leq m^-_{i,j}+1 \le n
% \qquad\mbox{for every $1\leq i<j\leq n$}.
% \end{equation}
%dror{Replace above with below}
\begin{align}
\label{eq:width-constraints}
1         & \leq m^-_{i,j} & 
m^+_{i,j} & \leq m^-_{i,j} + 1 &
m^+_{i,j} & \leq n-1 &
\mbox{for every $1\leq i<j\leq n$}.
\end{align}
Our goal is to find a \emph{realizing tree} $T=(V,E)$ on the prescribed labeled vertex set $V=\{1,\ldots,n\}$ such that
\begin{align}
\label{eq:dist-constraints}
m^-_{i,j} & \leq \dist_T(i,j)\leq m^+_{i,j} &
\mbox{for every $1\leq i<j\leq n$}.
\end{align}
Let $G_M=(V,E_M)$ be the graph of \emph{potential tree edges}, where
\begin{align*}
E_M=\{(i,j)\mid m^-_{i,j}=1,~i,j\in V\}.
\end{align*}
Every tree realizing $M$ is a spanning tree of $G_M$: if $(i,j)$ is a tree edge, 
then its distance is $1$, so the positive lower endpoint $m^-_{i,j}$ must equal $1$. 
All graphs considered hereafter are subgraphs of $G_M$. 
We assume that $G_M$ is connected, since otherwise there is no tree that realizes $M$.

\paragraph*{Compatible configurations and maximal cliques.}
A \emph{configuration} is a subgraph $Y=(V',E')$ of $G_M$ with $V'\subseteq V$ and $E'\subseteq E_M$. 
It is \emph{compatible} with $M$ if it is a \emph{tree} and it satisfies \Cref{eq:dist-constraints} for every pair $i,j\in V'$. 
In this terminology, our goal is to find a compatible configuration on the entire vertex set.

%dror{The above assumption may simplify arguments in the sequel.}
%igor{I am not sure it simplifies arguments much, we still need to argue every time that we explored the whole graph. I highlighted changes in the proofs, so you could judge yourself.}
%dror{It is natural to assume that even if it does not cause major simplifications.}

%dror{Should we define the notions of subgraph and induced subgraph?}
%igor{I think these are very common notions.}
%dror{You are right, but it does not take much space - see above.}

The \emph{composition} of configurations $Y_1$ and $Y_2$ is defined as the configuration
\begin{align*}
Y_1 \comp Y_2 = (V(Y_1) \cup V(Y_2), E(Y_1) \cup E(Y_2)).
\end{align*}
Note that different configurations may intersect (i.e., $V(Y_1) \cap V(Y_2) \neq \emptyset$).
Moreover, if $V(Y_1) \cap V(Y_2) = \emptyset$, then $Y_1 \comp Y_2$ is disconnected, 
so it is not a tree (and hence it is not compatible).

The basic building blocks used by our algorithm for constructing a realizing tree are \emph{maximal cliques} in $G_M$. 

\paragraph*{Basic properties.}
We now establish two basic observations concerning the interactions between maximal cliques and compatible configurations.
A \emph{star} is a $k$-node tree, $k\ge 2$, composed of a single center node connected to $k-1$ leaves.

\begin{observation}
\label[observation]{obs: star}
Let $Q$ be a maximal clique in $G_M$ and $T$ be a realizing tree for $M$. Then the induced subgraph $T[Q]$ is a compatible configuration and a star.
\end{observation}
\begin{proof}
A maximal clique $Q$ in a nonempty connected graph satisfies $|Q|\ge 2$. First, we show that $T[Q]$ is a star.
Consider the following two cases.

\begin{itemize}
\item $|Q|=2$: 
Let $Q = \{a,b\}$.
If $(a,b)\in E(T)$, then $T[Q]$ is a star composed of this single edge, and the observation follows.
The alternative ($(a,b)\not\in E(T)$) cannot happen, since then $\dist_T(a,b)=2$ by \Cref{eq:dist-constraints}, so there is a path $P = (a, x, b)$ in $T$, which implies that all three edges $(a,b)$, $(b,x)$ and $(x,a)$ occur in $G_M$, so $G_M[\{a,x,b\}]$ is a clique, contradicting the maximality of $Q$.

\item $|Q| \ge 3$: 
In this case, there must exist some $a,b \in Q$ that are not adjacent in $T$ (or else $T[Q]$ contains a cycle), so $\dist_T(a,b)=2$ by \Cref{eq:dist-constraints} and hence there exists a path $P = (a, x, b)$ in $T$. 
For any other $c \in Q \setminus\{a,b\}$, \Cref{eq:dist-constraints} again implies that $\dist_T(c,a)\le 2$ and $\dist_T(c, b)\le 2$, so $c$ is adjacent to $x$ or $c=x$. Since $Q$ is a maximal clique, it follows that $x \in Q$. Therefore, $T[Q]$ is a star whose center is $x$.
\end{itemize}
Since $T[Q]$ is a subtree of $T$, it satisfies distance constraints \eqref{eq:dist-constraints} and thus it is compatible.
\end{proof}

For a maximal clique $Q$ in $G_M$ and a vertex $x \in Q$, denote by $\Star^Q_x$ a star configuration spanning $Q$ and centered at $x$. 
(For $|Q|=2$, the two choices of center yield the same configuration.)

\begin{observation} 
\label[observation]{obs: center in intersection}
Consider a compatible configuration $Y$ and a star configuration $\Star^Q_x$ spanning a clique $Q$. 
Let $S = Q \cap V(Y)$. If
$|S| \ge 2$ and $Y \comp \Star^Q_x$ is compatible, then $x \in S$ and $Y[S] = \Star^Q_x[S]$.
\end{observation}

\hspace{-18pt}
\parbox{4in}{                      % create the first box 
\begin{minipage}{0.65\textwidth}    % decrease size of minipage
\begin{proof}
Assume toward contradiction that $x \not\in S$, and consider some $a,b \in S$. There is a unique path $P'_{a,b}=(a,x,b)$ between $a$ and $b$ in $\Star^Q_x$ (the red path in the figure).
%\Cref{fig: cycle in composition}). 
There is also a unique path $P_{a,b}$ between $a$ and $b$ in $Y$. If $P_{a,b} \neq P'_{a,b}$ (e.g., if $P_{a,b}$ is the green path in the figure,
%\Cref{fig: cycle in composition}), 
then these paths form a cycle in $Y \comp \Star^Q_x$, rendering $Y \comp \Star^Q_x$ non-compatible; a contradiction. It follows that for every $a,b\in S$, the path connecting them in $Y$ is $P_{a,b} = P'_{a,b} = (a,x,b)$. This, in turn, implies that $x \in S$ and $Y[S] = \Star^Q_x[S]$ is a star. 
%dror{The figure and especially the font in the figure can be smaller}
%igor{I am not very familiar with minipages, but I made the figure and the fonts smaller.}
\end{proof}
\end{minipage}
}
~                             % space between  boxes
\hspace{10pt}
\parbox{3.5in}{                       % create the second box 
\begin{minipage}{0.36\textwidth}    % decrease size of minipage
\centering
 \resizebox{0.75\textwidth}{!}{
\begin{tikzpicture}[
        mynode/.style={circle, draw, minimum size=0.8cm, line width=0.6pt},
    ]

% y config
\node[mynode] at (0, 0) (yu) {};

\node[mynode, below left = 2.5cm of yu] (yl) {$a$};

\node[mynode, below right = 2.5cm of yu] (yr) {$b$};

\node[mynode, above = 0.7cm of yl] (yl1) {};

\node[mynode, above = 0.7cm of yr] (yr1) {};

\draw[-, opacity=1, color=green, line width=1.6pt] (yl) -- (yl1);
\draw[-, opacity=1, color=green, line width=1.6pt] (yl1) -- (yr1);
\draw[-, opacity=1, color=green, line width=1.6pt] (yr1) -- (yr);

\draw [rounded corners=3mm, orange, fill=orange, fill opacity=0.1] (-3, -3) -- node [left, midway, scale = 1.3, opacity = 1]  {{$Y$}} (-3, 0.5) -- (3, 0.5) -- (3, -3) -- cycle;

\draw [rounded corners=3mm, black, dashed, fill={}, fill opacity=0] (-3.2, -3.2) -- node [left, midway, scale = 1.3, opacity = 1]  {{$S$}} (-3.2, -1.5) -- (3.2, -1.5) -- (3.2, -3.2) -- cycle;

% y^Q_x

\node[mynode, below = 2cm of yl] (xl) {};

\node[mynode, below = 2cm of yr] (xr) {};

\node[mynode, below = 3.5cm of yu] (x) {$x$};

\draw[-, opacity=1] (x) -- (xl);
\draw[-, opacity=1] (x) -- (xr);
\draw[-, opacity=1, color=red, line width=1.6pt] (x) -- (yl);
\draw[-, opacity=1, color=red, line width=1.6pt] (x) -- (yr);

\draw [rounded corners=3mm, blue, fill=blue, fill opacity=0.1] (-3, -6) -- node [left, midway, scale = 1.3, opacity = 1]  {{$\Star^Q_x$}} (-3, -1.7) -- (3, -1.7) -- (3, -6) -- cycle;

\end{tikzpicture}
}
\end{minipage}
}

\bigskip

\section{Warm-up: an Exponential Algorithm}

In preparation for introducing our polynomial algorithm for the problem, 
we present a relatively simple exponential time algorithm $\ExponentialAlgo$ for the problem, 
and then discuss the key ideas needed in order to transform it into a polynomial one.

The idea behind the exponential algorithm is to use \Cref{obs: star} in order to find all the compatible configurations with vertex set $V$ greedily, by considering one maximal clique in $G_M$ after another. 
The algorithm maintains a set $\cV$ of vertices that were already \emph{included} in some previously examined maximal clique, 
and a collection of compatible configurations called $\CC$ containing, 
for every realizing tree $T$, the restriction $T[\cV]$ to the current vertex set $\cV$.

%all compatible configurations
%\footnote{This property does not hold for the polynomial algorithm of \Cref{sec:poly-alg}.} over $\cV$.
%Every such compatible configuration in $\CC$ is a tree containing all the base vertices included in the current $\cV$.

The algorithm starts from an arbitrary vertex $v$, setting $\cV = \{v\}$ and $\CC = \{(\{v\}, \emptyset)\}$, the only configuration over it. Then, the algorithm gradually extends these sets using the key \emph{fusing} operation, defined next. 

For a pair $\{w,w'\}$ of adjacent vertices in $G_M$, denote by $MQ(w,w')$ the set of all maximal cliques containing $\{w, w'\}$.
Each iteration picks an \emph{extension edge} $(w,w') \in E_M$ such that $w \in \cV$ and $w' \notin \cV$. It then considers an arbitrary maximal clique $Q \in MQ(w,w')$, adds its vertices to $\cV$ and then \emph{fuses} $Q$ to $\CC$, meaning that it extends every compatible configuration $Y$ in $\CC$ by every possible star $\Star^Q_x$ over $Q$. Formally, it sets $\cV \gets \cV \cup Q$ and $\CC ~\gets~ \Fuse(\CC,Q)$, where
\begin{equation*}
\mbox{$\Fuse(\CC,Q)$} ~=~ \{Y \comp \Star^Q_x ~\mid~ Y \in \CC,~ x \in Q,~ \text{$Y \comp \Star^Q_x$ is compatible}\}.
\end{equation*}
If $\CC$ is non-empty, then the algorithm proceeds to the next iteration. Otherwise, the algorithm returns $\emptyset$, signaling that there is no compatible configurations.
This continues as long as an extension edge can be found in $E_M$.
As the set $\cV$ of included vertices increases with every iteration, at some point there will be no extension edges left in $E_M$. The algorithm will then terminate the main loop and output \emph{all} compatible configurations in $\CC$.

A formal pseudocode of $\ExponentialAlgo$ is given in \Cref{algo: exp}. We next provide a correctness proof.

%%%%%%%%%%%%%%%%%%%%%%%%%%%%%%%
\begin{algorithm} [htb]
\caption{$\ExponentialAlgo$}
\label{algo: exp}
\DontPrintSemicolon
%\tcc{Initialize $\cV$ and $\CC$ with some arbitrary vertex $v$}
Pick a vertex $v \in V$; set $\cV \gets \{v\}$ and $\CC \gets\{(\{v\}, \emptyset)\}$
\\
\While{
%there are vertices $w \in \cV$ and $w' \in V \setminus \cV$ such that $(w, w') \in E_M$
$E_M[\cV, V \setminus \cV] \neq \emptyset$}{
    Choose some arbitrary $(w,w') \in E_M[\cV, V \setminus \cV] $ 
    \\
    \label{SA:Step 2}
    Choose some arbitrary $Q \in MQ(w, w')$ \\
    \label{SA:Step 3}
    $\CC \gets$ $\Fuse(\CC,Q)$
    \label{SA:Step 4}
    \\
    \lIf{$\CC=\emptyset$}{\bf return $\emptyset$ 
    %igor{We can add this line, if you think it makes the algorithm more intuitive, but we then need to add a few lines to proofs and explanation. Again, I added them so you can judge yourself.}
    %dror{It is intuitive and it matches the description of the algorithm.}
    } 
    $\cV \gets \cV \cup Q$
    \label{SA:Step 5}
}
{\bf return \CC}
\end{algorithm}
%%%%%%%%%%%%%%%%%%%%%%%%%%%%%%%%%%

Let $Q_i$, $\cV_i$ and $\CC_i$ be the values of the variables $Q$, $\cV$ and $\CC$, resp., at the end of iteration $i$ of the main loop in 
$\ExponentialAlgo$ (\Cref{algo: exp}). In particular, $\cV_0 = \{v\}$, $\CC_0 = \{(\{v\}, \emptyset)\}$ and 
$\CC_{i+1} \gets \Fuse(\CC_i,Q_{i+1}).$

\begin{observation}
\label[observation]{obs: compatibility of composition}
Let $T$ be a realizing tree and $A, B \subseteq V$ such that $A \cap B \neq \emptyset$. If $T[A]$ and $T[B]$ are compatible, then $T[A \cup B]= T[A] \comp T[B]$ and it is compatible.
\end{observation}
\begin{proof}
The compatibility of $T[A]$ and $T[B]$ implies that they are both trees. Since $A \cap B \neq \emptyset$, $T[A] \comp T[B]$ is a tree as well. To verify the claimed equality, suppose that an edge of $T[A\cup B]$ were absent from $T[A]\comp T[B]$. Its endpoints would have to belong to $A\setminus B$ and $B\setminus A$, respectively; since the two connected subtrees intersect, their composition already contains a path between these endpoints, and the additional edge would create a cycle in $T$, a contradiction. Hence, $T[A\cup B]=T[A]\comp T[B]$. Clearly, $T[A] \comp T[B]$ is a subtree of $T$, so it is compatible by the definition of compatible configurations.
\end{proof}
\begin{lemma}
\label{lem: exp correctness}
For any realizing tree $T$ and any iteration $i$ of the main loop in \Cref{algo: exp} $(\ExponentialAlgo)$,  $T[\cV_i] \in \CC_i$.
\end{lemma}
\begin{proof}
The proof is by induction on the iterations of the loop. 
In the base case (initial state), the claim holds trivially. Consider some realizing tree $T$ and assume that the inductive claim holds for $i$, namely, $T[\cV_i] \in \CC_{i}$. 
By \Cref{obs: star}, $T[Q_{i+1}] = \Star^{Q_{i+1}}_{x}$ for some $x \in Q_{i+1}$. Note that there is at least one vertex $w \in \cV_i \cap Q_{i+1}$ by Steps \ref{SA:Step 2} and \ref{SA:Step 3} of the algorithm. 
Therefore, by \Cref{obs: compatibility of composition},
$T[\cV_{i+1}] = T[\cV_{i} \cup Q_{i+1}] = T[\cV_{i}] \comp \Star^{Q_{i+1}}_{x}$ 
is compatible, and by Step \ref{SA:Step 4} of the algorithm it is in $\CC_{i+1}$.
In particular, $\CC_{i+1} = \emptyset$ contradicts the assumption that $T$ is a realizing tree.
\end{proof}

Since at each iteration $\CC$ contains only compatible configurations, 
it follows that if $\cV = V$ at the end of $\ExponentialAlgo$ (\Cref{algo: exp}), 
then all configurations returned by the algorithm are realizing trees. 
Moreover, by \Cref{lem: exp correctness}, every realizing tree is contained in $\CC$. 
On the other hand, if $\cV \neq V$ at the end of the execution, then $G_M$ is not connected, contradicting the initial assumption. Therefore, the algorithm solves the $\TrangeRtwo$ problem.
%dror{But we can assume that $G_M$ is connected.}
%igor{We still need to argue that $\cV = V$ in the end.}

Toward analyzing the time complexity of the algorithm, note that its number of iterations 
%of the algorithm 
is bounded by the number of vertices, $n$. However, 
the set $\CC$ might grow exponentially with $\cV$. In particular, each execution of Step \ref{SA:Step 4} of the algorithm might \emph{double} the size of the set $\CC$. 
To analyze the circumstances when this unfortunate situation might appear, we prove the following lemmas.

Denote the \emph{radius-$i$ neighborhood} of a vertex $v$ in a subgraph $H$ by 
$\Gamma_H(v,i) = \{w \in V(H) \mid \dist_H(v, w) \le i\}$.

\begin{lemma}
\label{lem: different distances}
Let $Y, Y'$ be compatible configurations on a common vertex set $\cV = \cV(Y) = \cV(Y')$ 
and $p \in \cV$.
If $Y \neq Y'$ (i.e., $E(Y) \neq E(Y')$),
then there exists a vertex $z \in \cV$ such that $\dist_Y(p, z) \neq \dist_{Y'}(p, z)$.
\end{lemma}
\begin{proof}
Assume, toward contradiction, that $\dist_Y(p, z) = \dist_{Y'}(p, z)$, for every $z \in \cV$.
Letting $V_i = \Gamma_Y(p,i)$ and $V'_i = \Gamma_{Y'}(p,i)$ for every $i\ge 0$, 
this assumption implies that
\begin{equation}
\label{eq:distance_layers}
V_i = V'_i \mbox{ for every } i\ge 0.
\end{equation}
We next show by induction on $i$ that the Equation \eqref{eq:distance_layers} implies $Y[V_i] = Y'[V_i']$ for every $i \ge 0$ and thus leads to contradiction, proving the lemma.

\smallskip

%%%%%%%%%%%%%%%%%%%%%%%%%%%%%%%%%%%%
\hspace{-18pt}
\parbox{4in}{                      % create the first box 
\begin{minipage}{0.5\textwidth}    % decrease size of minipage
The base case follows trivially since $V_0 = V'_0 = \{p\}$, so $Y[V_0] = Y'[V_0']$.
For the inductive step $i+1$, by the induction hypothesis, $Y[V_i] = Y'[V_i']$.
Note that $Y[V_i]$ and $Y'[V_i]$ form trees of depth $i$ and every $v \in V_{i} \setminus V_{i-1}$ is a leaf of depth $i$ in these trees (see figure).
%\Cref{fig: trees of depth i+1}). 

Assume toward contradiction that $Y[V_{i+1}] \neq Y'[V_{i+1}]$. Then, the difference must occur on the lowest level, namely, there must be some leaf $u \in V_{i+1} \setminus V_i$ and distinct vertices $v,v' \in V_i$ such that $u$ is adjacent to $v$ in $Y[V_{i+1}]$ and to $v'$ in $Y'[V_{i+1}]$
(see figure).
%\Cref{fig: trees of depth i+1}).
\end{minipage}
}
~                             % space between  boxes
\hspace{-20pt}
\parbox{4in}{                       % create the second box 
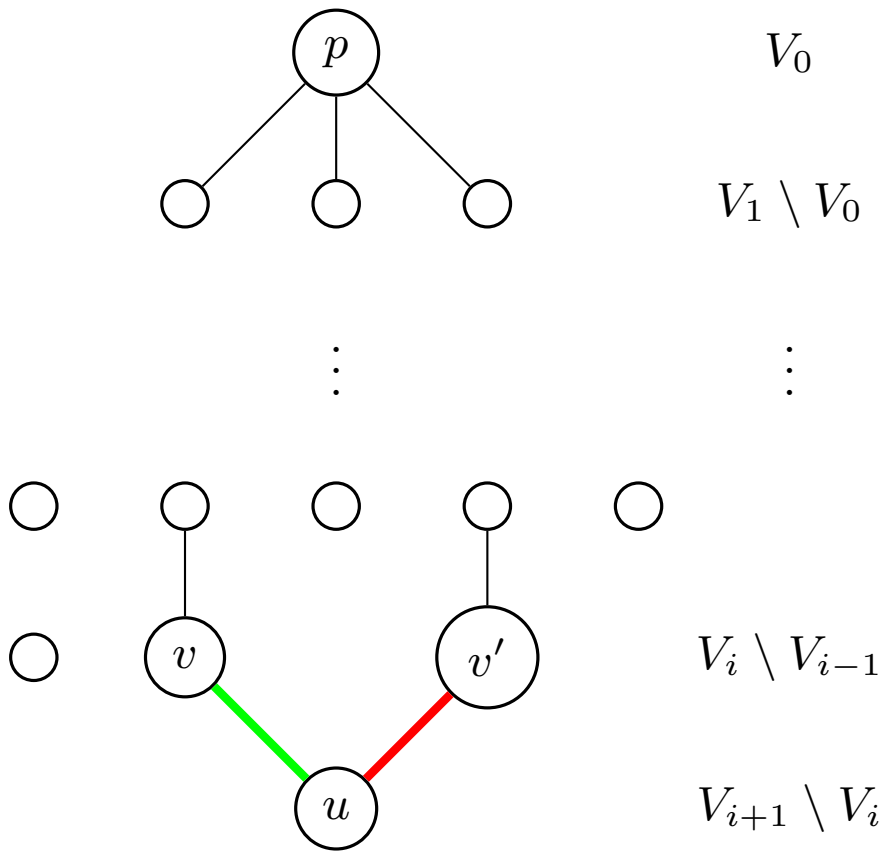
\begin{minipage}{0.5\textwidth}    % decrease size of minipage
\begin{footnotesize}
%    \resizebox{0.8\textwidth}{!}{
    \begin{tikzpicture}[
            mynode/.style={circle, draw, line width=0.6pt},
        ]
    
    \node[mynode] at (0, 0) (p) {$p$};

    \node[] at (3, 0) (V0) {$V_0$};
    
    \node[mynode] at (-1, -1) (x1) {};

    \node[mynode] at (0, -1) (x2) {};

    \node[mynode] at (1, -1) (x3) {};

    \node[] at (3, -1) (V1) {$V_1 \setminus V_0$};
    
    \node[] at (0, -2) (dots) {$\vdots$};

    \node[] at (3, -2) (Vdots) {$\vdots$};
    
    \node[mynode] at (-2, -3) (a1) {};

    \node[mynode] at (-1, -3) (a2) {};

    \node[mynode] at (0, -3) (a3) {};

    \node[mynode] at (1, -3) (a4) {};

    \node[mynode] at (2, -3) (a5) {};

    \node[mynode] at (-2, -4) (y1) {};

    \node[mynode] at (-1, -4) (y2) {$v$};

    \node[mynode] at (1, -4) (y3) {$v'$};

    \node[] at (3, -4) (Vn-1) {$V_{i} \setminus V_{i-1}$};

    \node[mynode] at (0, -5) (z2) {$u$};

    \node[] at (3, -5) (Vn) {$V_{i+1} \setminus V_{i}$};
    
    \draw[-, opacity=1] (p) -- (x1);
    \draw[-, opacity=1] (p) -- (x2);
    \draw[-, opacity=1] (p) -- (x3);
    \draw[-, opacity=1] (a2) -- (y2);
    \draw[-, opacity=1, color=green, line width=1.6pt] (y2) -- (z2);
    \draw[-, opacity=1] (y3) -- (a4);
     \draw[-, opacity=1, color=red, line width=1.6pt] (y3) -- (z2);
    
    \end{tikzpicture}
%    }
\end{footnotesize}
\end{minipage}
}

%\bigskip
\noindent
This adjacency implies that $v, v' \in V_i \setminus V_{i-1}$. As $Y$ is a tree, it follows that $\dist_{Y[V_i]}(v, v') \ge 2$. Therefore, $\dist_{Y[V_{i+1}]}(u, v') \ge 3$, while $\dist_{Y'[V_{i+1}]}(u, v') = 1$. 
Thus, the two configurations assign to the same pair $(u,v')$ distances that differ by at least two. By \Cref{eq:width-constraints,eq:dist-constraints}, they cannot both satisfy the interval $[m^-_{u,v'},m^+_{u,v'}]$, whose width is at most one, contradicting the compatibility of $Y$ and $Y'$.
\end{proof}

We next characterize the cases where the set $\CC$ of compatible configurations exhibits benign (at most linear) growth. 
The resulting characterization (\Cref{lem: CC growth}) will be used later, in \Cref{sec:complexity}, 
when analyzing the polynomial algorithm.
Let $Q$ be a maximal clique and $\cV \subseteq V$, 
%dror{$\subset$ or $\subsetneq$?}
%igor{I do not see how the argument breaks in the case of equality.}
%dror{This was not my intention. People use $\subseteq$ for subset or equal and $\subsetneq$ means a proper subset, while $\subset$ is ambiguous.}
such that $\cV\cap Q \neq \emptyset$. 
Let $\CC$ be an arbitrary 
set of compatible configurations on the vertex set $\cV$ (not necessarily the one generated by the exponential algorithm), 
and let $\CC' =  \Fuse(\CC,Q)$.
We show in \Cref{lem: CC growth} that if $|Q \cap \cV| \not= 2$, then the growth of $\CC$ is only linear in the number of vertices added to $\cV$, i.e., $|\CC'| \le |\CC| + |Q|$.

To establish the characterization of \Cref{lem: CC growth}, we examine two cases separately.

\begin{itemize}
%\inline $\bullet$ 
\item $|\cV \cap Q| \geq 3$:
This case turns out to be very benign.
Consider configurations $Y \in \CC$ and $\Star^Q_x$ for $x \in Q$. If $Y \comp \Star^Q_x$ is compatible, then $Y[Q\cap \cV] = \Star^Q_x[Q\cap \cV]$ is a star by \Cref{obs: center in intersection}. Since the star $Y[Q\cap \cV]$ contains at least three vertices, its center can be uniquely determined, unlike in the case of two vertices, and it must coincide with $x$, unlike in the case of one vertex. It follows that for any $Y \in \CC$ there is at most one $x \in Q$ (namely, the center of the star $Y[Q\cap \cV]$) for which $Y \comp \Star^Q_x$ is compatible.
Hence in this case the situation is even better - the collection $\CC$ does not grow at all ($|\CC'| \le |\CC|$). 
%yingli{In the analysis, I do not see how the condition $|\cV \cap Q| \geq 3$ is used.}
%igor{Center of a star with three or more vertices can be uniquely determined (the only vertex with degree greater than one). I tried to add a clarifying sentence}

%\inline $\bullet$ 
\item $|\cV \cap Q| = 1$: 
Let $\{p\} =  \cV\cap Q$.
For $Y \in \CC$, denote 
\[ 
S^Q_Y
= \set{\Star^Q_x \mid x \in Q ~\text{and}~ Y \comp \Star^Q_x ~ \text{is compatible}}
~. 
\]
% Note that $|\CC'| = \sum_{Y \in \CC} |S^Q_Y|$. 
%dror{Make this an observation?}
%igor{We only use this fact in one place, so I do not think we should. However, we probably should move this fact after the lemma to the place where it is used. Let me know if you agree.}
%dror{I agree.}
%Indeed, by the definition of $\Fuse$, every $Z\in\CC'$ equals $Y\comp\Star^Q_x$ for some $Y\in\CC$ and $\Star^Q_x\in S^Q_Y$, which means that $|\CC'|\le\sum_{Y\in\CC}|S^Q_Y|$. Conversely, since $|\cV\cap Q|=1$, the pair is recoverable from $Z$: $Y=Z[\cV]$ and $\Star^Q_x=Z[Q]$. Hence distinct pairs yield distinct elements, and equality holds.
% Since $|\cV \cap Q| = 1$, it follows that $Y = Y'[\cV]$ and $\Star^Q_x = Y'[Q]$, so different pairs of $Y$ and $\Star^Q_x$ lead to different configurations in $\CC'$ implying $|\CC'| = \sum_{Y \in \CC} |S^Q_Y|$.
To deal with this case we will first need the following lemma.
\end{itemize}

\medskip
\begin{lemma}
\label{lem: configs intersection}
Let $\cV \cap Q = \{ p\}$, for any distinct $Y, Y' \in \CC$ if $|S^Q_Y| \ge 2$ and $|S^Q_{Y'}|\ge 2$, then $S^Q_{Y} \cap S^Q_{Y'} = \emptyset$.
%dror{"or" or "and"}
%igor{"or". To avoid confusion I guess it is better to rewrite the lemma as "If $|S^Q_Y| \ge 2$ and $|S^Q_{Y'}|\ge 2$, then $S^Q_{Y} \cap S^Q_{Y'} = \emptyset$". It is proved and used this way. Let me know if you agree.}
%dror{I agree.}
\end{lemma}
\begin{proof}
If $|Q| = 2$,
%dror{$|Q| = 2$?}
%igor{Nothing breaks if we assume that a clique is just one vertex, so I do not see why to specify. It can not be empty, because  $\cV \cap Q = \{ p\}$}
%dror{but we always have $|Q| \geq 2$.}
then $|\{\Star^Q_x \mid x\in Q\}| = 1$ and the claim follows trivially. 
So hereafter suppose $|Q|\ge 3$. 
Assume towards contradiction there exists $\Star^Q_x \in S^Q_Y \cap S^Q_{Y'}$.
Consider a vertex $z \in \cV$ such that $\dist_Y(p, z) \neq \dist_{Y'}(p,z)$ (such $z$ exists by \Cref{lem: different distances}). 
Since both $Y$ and $Y'$ are compatible and the prescribed interval for $(p,z)$ 
has width at most one by \eqref{eq:width-constraints},
their distinct integer distances are consecutive. We may therefore assume without loss of generality that $\dist_Y(p,z)=d$ and $\dist_{Y'}(p,z)=d-1$ for some integer $d\geq2$. Note that, since all paths from $z$ to the vertices of $Q\setminus\{p\}$ pass through $p$, the roles of $Y$ and $Y'$ in the following argument are determined solely by their respective distances from $p$ to $z$. 
We examine two cases.
\begin{itemize}
%\inline $\bullet$ 
\item $x = p$:
Let $\Star^Q_{x'}$ be any configuration in $S^Q_Y \setminus\{\Star^Q_x\}$ and $v$ be any vertex in $Q \setminus\{x,x'\}$. As illustrated in the three sub-figures of \Cref{fig: modifications}, 
\begin{align*}
\dist_{Y \comp \Star^Q_x}(v,z)    & = d+1, \\
\dist_{Y' \comp \Star^Q_x}(v,z)   & = d, \\
\dist_{Y \comp \Star^Q_{x'}}(v,z) & = d+2,
\end{align*}
The first and third of these configurations assign to the same pair $(v,z)$ the distances $d+1$ and $d+2$, while the second assigns it distance $d$. In particular, the second and third distances differ by two and cannot both lie in the prescribed interval $[m^-_{v,z},m^+_{v,z}]$, whose width is at most one by \eqref{eq:width-constraints}. 
Hence, either $Y'\comp\Star^Q_x$ or $Y\comp\Star^Q_{x'}$ is incompatible, contradicting the choices $\Star^Q_x\in S^Q_{Y'}$ and $\Star^Q_{x'}\in S^Q_Y$.

%%%%%%%%%%%%%%%%%%%%%%%%%%%%%
\begin{figure}[t]
    \centering
\begin{tabular}{c@{\hspace{20pt}}c@{\hspace{20pt}}c}
%%%%%%%%%%%%%%%%%%%%%%%%%%%%%%%%%%%%%%%%
    \begin{subfigure}{.27\textwidth}
    \centering
    \resizebox{1\textwidth}{!}{
    \tikzset{
    myptr/.style={-{Stealth[scale=1.5]}},
    }
            
    \definecolor{gr}{rgb}{0.7, 0.7, 0.7}
            
    \begin{tikzpicture}[
        mynode/.style={circle, draw, minimum size=1cm, line width=0.6pt, font=\Large},
        myellipse/.style={ellipse, draw, minimum size=1cm, line width=0.6pt, font=\Large},
    ]
        
        \node[myellipse] (p) {$p=x$};
            
        \node[mynode, below left = 1.5cm of p] (q1) {$x'$};

        \node[mynode, below right = 1.5cm of p] (q2) {$v$};

        \node[mynode, above = 1.5cm of p] (y1) {};

        \node[mynode, above = 1.5cm of y1] (y2) {};

        \node[right = 1.5cm of y1] (n) {};
            
        \node[mynode, above = 0.7cm of n] (y3) {};

        \node[mynode, below = 0.7cm of n] (z) {$z$};

            \draw[-, opacity=1] (p) -- (q1);
            \draw[-, opacity=1] (p) -- (q2);
            \draw[-, opacity=1] (p) -- (y1);
            \draw[-, opacity=1] (y2) -- (y1);
            \draw[-, opacity=1] (y1) -- (y3);
            \draw[-, opacity=1] (y3) -- (z);

        \draw [rounded corners=3mm, orange, fill=orange, fill opacity=0.1] (-3.5, 6) -- node [left, midway, scale = 1.8, opacity = 1]  {{$Y$}} (-3.5, -1) -- (3.5, -1) -- (3.5, 6) -- cycle;

            \draw [rounded corners=3mm, blue, fill=blue, fill opacity=0.1] (-3.5, 0.6) -- node [left, midway, scale = 1.8, opacity = 1]  {{$\Star^Q_x$}} (-3.5, -3) -- (3.5, -3) -- (3.5, 0.5) -- cycle;
            
            \end{tikzpicture}
            }
            \caption{\small\sf $Y \comp \Star^Q_x$}
            %\label{fig: modification one}
            \end{subfigure}
        %%%%%%%%%%%%%%%%%%%%%%%%%%%%%%%%%%%%%%%%
        &
        %%%%%%%%%%%%%%%%%%%%%%%%%%%%%%%%%%%%%%%%
            \begin{subfigure}{.27\textwidth}
            \centering
            \resizebox{1\textwidth}{!}{
            \tikzset{
            myptr/.style={-{Stealth[scale=1.5]}},
            }
            
            \definecolor{gr}{rgb}{0.7, 0.7, 0.7}
            
            \begin{tikzpicture}[
             mynode/.style={circle, draw, minimum size=1cm, line width=0.6pt, font=\Large},
             myellipse/.style={ellipse, draw, minimum size=1cm, line width=0.6pt, font=\Large},
            ]
        
            \node[myellipse] (p) {$p=x$};
            
            \node[mynode, below left = 1.5cm of p] (q1) {$x'$};

            \node[mynode, below right = 1.5cm of p] (q2) {$v$};

            \node[mynode, above = 1.5cm of p] (y1) {};

            \node[mynode, above = 1.5cm of y1] (y2) {};

            \node[right = 1.5cm of y1] (n) {};
            
            \node[mynode, above = 0.7cm of n] (y3) {};

            \node[mynode, below = 0.7cm of n] (z) {$z$};

            \draw[-, opacity=1] (p) -- (q1);
            \draw[-, opacity=1] (p) -- (q2);
            \draw[-, opacity=1] (p) -- (y1);
            \draw[-, opacity=1] (y2) -- (y1);
            \draw[-, opacity=1] (y1) -- (y3);
            \draw[-, opacity=1] (y1) -- (z);

            \draw [rounded corners=3mm, orange, fill=orange, fill opacity=0.1] (-3.5, 6) -- node [left, midway, scale = 1.8, opacity = 1]  {{$Y'$}} (-3.5, -1) -- (3.5, -1) -- (3.5, 6) -- cycle;

            \draw [rounded corners=3mm, blue, fill=blue, fill opacity=0.1] (-3.5, 0.6) -- node [left, midway, scale = 1.8, opacity = 1]  {{$\Star^Q_x$}} (-3.5, -3) -- (3.5, -3) -- (3.5, 0.5) -- cycle;
            
            \end{tikzpicture}
            }
            \caption{\small\sf $Y' \comp \Star^Q_x$}
            %\label{fig: modification two}
            \end{subfigure}
        %%%%%%%%%%%%%%%%%%%%%%%%%%%%%%%%%%%%%%%%
         &
        %%%%%%%%%%%%%%%%%%%%%%%%%%%%%%%%%%%%%%%%
            \begin{subfigure}{.27\textwidth}
            \centering
            \resizebox{1\textwidth}{!}{
            \tikzset{
            myptr/.style={-{Stealth[scale=1.5]}},
            }
            
            \definecolor{gr}{rgb}{0.7, 0.7, 0.7}
            
            \begin{tikzpicture}[
             mynode/.style={circle, draw, minimum size=1cm, line width=0.6pt, font=\Large},
             myellipse/.style={ellipse, draw, minimum size=1cm, line width=0.6pt, font=\Large},
             ]
        
            \node[myellipse] (p) {$p=x$};
            
            \node[mynode, below left = 1.5cm of p] (q1) {$x'$};

            \node[mynode, below right = 1.5cm of p] (q2) {$v$};

            \node[mynode, above = 1.5cm of p] (y1) {};

            \node[mynode, above = 1.5cm of y1] (y2) {};

            \node[right = 1.5cm of y1] (n) {};
            
            \node[mynode, above = 0.7cm of n] (y3) {};

            \node[mynode, below = 0.7cm of n] (z) {$z$};

            \draw[-, opacity=1] (p) -- (q1);
            \draw[-, opacity=1] (q1) -- (q2);
            \draw[-, opacity=1] (p) -- (y1);
            \draw[-, opacity=1] (y2) -- (y1);
            \draw[-, opacity=1] (y1) -- (y3);
            \draw[-, opacity=1] (y3) -- (z);

            \draw [rounded corners=3mm, orange, fill=orange, fill opacity=0.1] (-3.5, 6) -- node [left, midway, scale = 1.8, opacity = 1]  {{$Y$}} (-3.5, -1) -- (3.5, -1) -- (3.5, 6) -- cycle;

            \draw [rounded corners=3mm, blue, fill=blue, fill opacity=0.1] (-3.5, 0.6) -- node [left, midway, scale = 1.8, opacity = 1]  {{$\Star^Q_{x'}$}} (-3.5, -3) -- (3.5, -3) -- (3.5, 0.5) -- cycle;
            
            \end{tikzpicture}
            }
            \caption{\small\sf $Y \comp \Star^Q_{x'}$}
            %\label{fig: modification three}
            \end{subfigure}
        %%%%%%%%%%%%%%%%%%%%%%%%%%%%%%%%%%%%%%%%
        \end{tabular}
            \caption{\small\sf Illustration for the case of $x=p$. The distance between $p$ and $z$ in $Y$ (sub-figures (a) and (c)) is $d=3$, and in $Y'$ (sub-figure (b)) is $d-1=2$.
            %For a vertex $v\in Q\setminus\{x,x'\}$, the three displayed configurations give the consecutive distances $d+1$, $d$, and $d+2$ from $v$ to $z$. A range of width one cannot contain all three values, yielding the contradiction used in \Cref{lem: configs intersection}.
            }
            \label{fig: modifications}
        \end{figure}
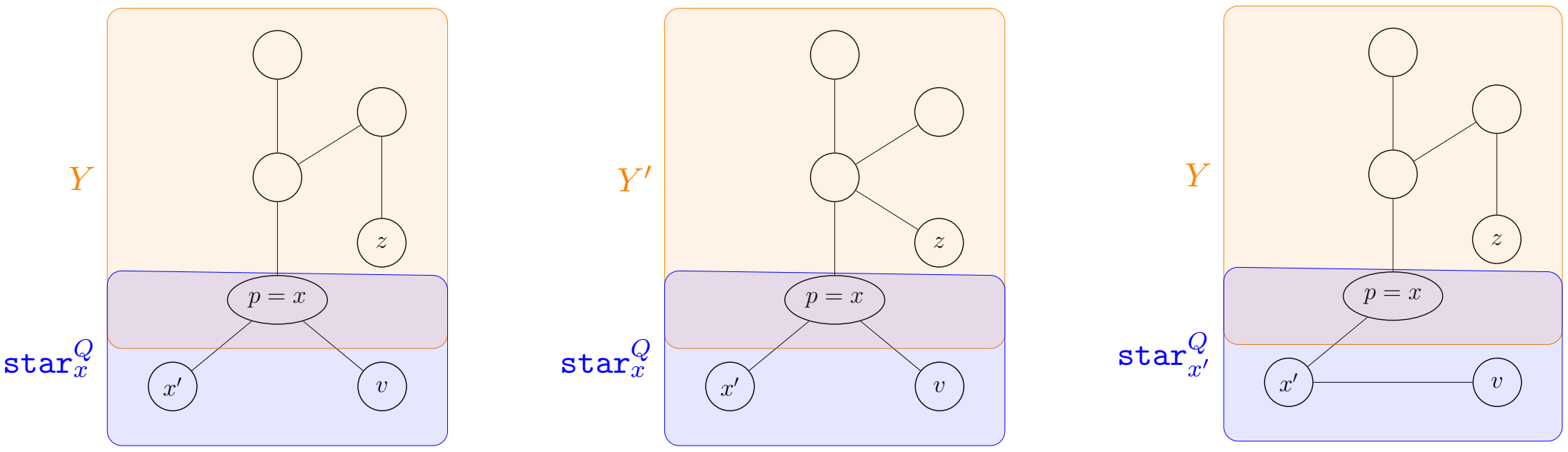
        %%%%%%%%%%%%%%%%%%%%%%%%%%%%%%%

%\inline $\bullet$ 
\item $x \neq p$:
Let $\Star^Q_{x'} $ be any configuration in $S^Q_{Y'} \setminus \{\Star^Q_x\}$. There are two subcases to consider. If $x' \neq p$, then take $v = x'$. If $x' = p$, then let $v$ be any vertex in $Q \setminus\{x, x'\}$. 
The first and second subcases are illustrated in the three subfigures of \Cref{fig: modifications prime 1} and \Cref{fig: modifications prime 2}, respectively. 
In either sub-case, we have
\begin{align*}
\dist_{Y \comp \Star^Q_x}(v,z)     & = d+2, \\
\dist_{Y' \comp \Star^Q_x}(v,z)    & = d + 1, \\
\dist_{Y' \comp \Star^Q_{x'}}(v,z) & = d.
\end{align*}

%%%%%%%%%%%%%%%%%%%%%%%%%%%%%
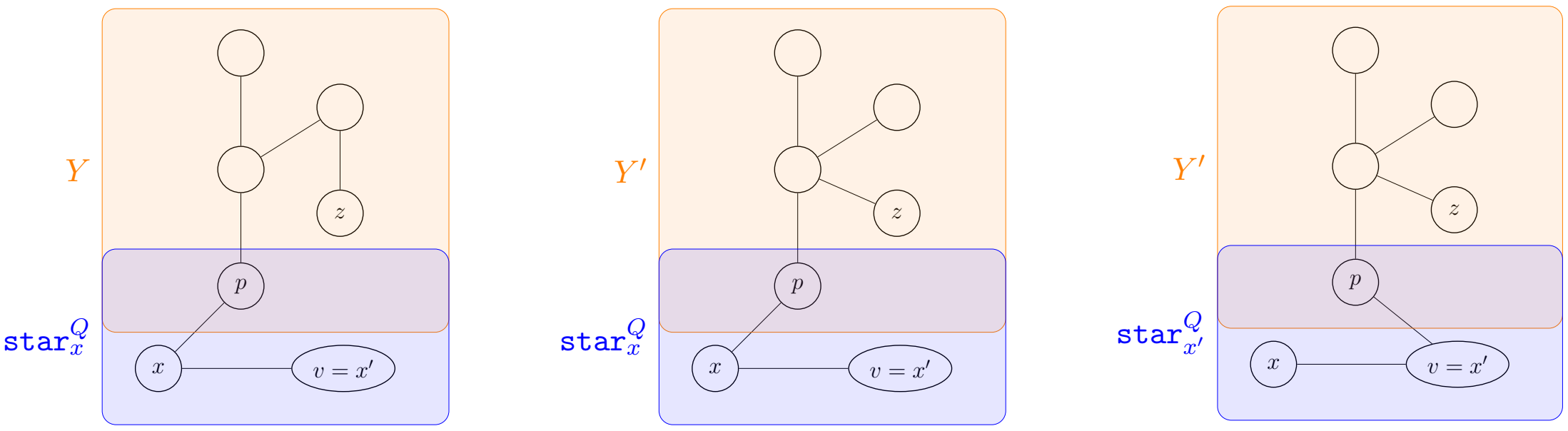
\begin{figure}[t]
    \centering
\begin{tabular}{c@{\hspace{20pt}}c@{\hspace{20pt}}c}
%%%%%%%%%%%%%%%%%%%%%%%%%%%%%%%%%%%%%%%%
    \begin{subfigure}{.27\textwidth}
            \centering
            \resizebox{1\textwidth}{!}{
            \tikzset{
            myptr/.style={-{Stealth[scale=1.5]}},
            }
            
            \definecolor{gr}{rgb}{0.7, 0.7, 0.7}
            
            \begin{tikzpicture}[
             mynode/.style={circle, draw, minimum size=1cm, line width=0.6pt, font=\Large},
        myellipse/.style={ellipse, draw, minimum size=1cm, line width=0.6pt, font=\Large},
        ]
        
            \node[mynode] (p) {$p$};
            
            \node[mynode, below left = 1.5cm of p] (q1) {$x$};

            \node[myellipse, below right = 1.5cm of p] (q2) {$v=x'$};

            \node[mynode, above = 1.5cm of p] (y1) {};

            \node[mynode, above = 1.5cm of y1] (y2) {};

            \node[right = 1.5cm of y1] (n) {};
            
            \node[mynode, above = 0.7cm of n] (y3) {};

            \node[mynode, below = 0.3cm of n] (z) {$z$};

            \draw[-, opacity=1] (p) -- (q1);
            \draw[-, opacity=1] (q1) -- (q2);
            \draw[-, opacity=1] (p) -- (y1);
            \draw[-, opacity=1] (y2) -- (y1);
            \draw[-, opacity=1] (y1) -- (y3);
            \draw[-, opacity=1] (y3) -- (z);

            \draw [rounded corners=3mm, orange, fill=orange, fill opacity=0.1] (-3, 6) -- node [left, midway, scale = 1.8, opacity = 1]  {{$Y$}} (-3, -1) -- (4.5, -1) -- (4.5, 6) -- cycle;

            \draw [rounded corners=3mm, blue, fill=blue, fill opacity=0.1] (-3, 0.8) -- node [left, midway, scale = 1.8, opacity = 1]  {{$\Star^Q_x$}} (-3, -3) -- (4.5, -3) -- (4.5, 0.8) -- cycle;
            
            \end{tikzpicture}
            }
            \caption{\small\sf $Y \comp \Star^Q_x$}
            %\label{fig: modification one prime}
            \end{subfigure}
        %%%%%%%%%%%%%%%%%%%%%%%%%%%%%%%%%%%%%%%%
        &
        %%%%%%%%%%%%%%%%%%%%%%%%%%%%%%%%%%%%%%%%
            \begin{subfigure}{.27\textwidth}
            \centering
            \resizebox{1\textwidth}{!}{
            \tikzset{
            myptr/.style={-{Stealth[scale=1.5]}},
            }
            
            \definecolor{gr}{rgb}{0.7, 0.7, 0.7}
            
            \begin{tikzpicture}[
             mynode/.style={circle, draw, minimum size=1cm, line width=0.6pt, font=\Large},
        myellipse/.style={ellipse, draw, minimum size=1cm, line width=0.6pt, font=\Large},
        ]
        
            \node[mynode] (p) {$p$};
            
            \node[mynode, below left = 1.5cm of p] (q1) {$x$};

            \node[myellipse, below right = 1.5cm of p] (q2) {$v=x'$};

            \node[mynode, above = 1.5cm of p] (y1) {};

            \node[mynode, above = 1.5cm of y1] (y2) {};

            \node[right = 1.5cm of y1] (n) {};
            
            \node[mynode, above = 0.7cm of n] (y3) {};

            \node[mynode, below = 0.3cm of n] (z) {$z$};

            \draw[-, opacity=1] (p) -- (q1);
            \draw[-, opacity=1] (q1) -- (q2);
            \draw[-, opacity=1] (p) -- (y1);
            \draw[-, opacity=1] (y2) -- (y1);
            \draw[-, opacity=1] (y1) -- (y3);
            \draw[-, opacity=1] (y1) -- (z);

            \draw [rounded corners=3mm, orange, fill=orange, fill opacity=0.1] (-3, 6) -- node [left, midway, scale = 1.8, opacity = 1]  {{$Y'$}} (-3, -1) -- (4.5, -1) -- (4.5, 6) -- cycle;

            \draw [rounded corners=3mm, blue, fill=blue, fill opacity=0.1] (-3, 0.8) -- node [left, midway, scale = 1.8, opacity = 1]  {{$\Star^Q_x$}} (-3, -3) -- (4.5, -3) -- (4.5, 0.8) -- cycle;
            
            \end{tikzpicture}
            }
            \caption{\small\sf $Y' \comp \Star^Q_x$}
            %\label{fig: modification two prime}
            \end{subfigure}
        %%%%%%%%%%%%%%%%%%%%%%%%%%%%%%%%%%%%%%%%
         &
        %%%%%%%%%%%%%%%%%%%%%%%%%%%%%%%%%%%%%%%%
            \begin{subfigure}{.27\textwidth}
            \centering
            \resizebox{1\textwidth}{!}{
            \tikzset{
            myptr/.style={-{Stealth[scale=1.5]}},
            }
            
            \definecolor{gr}{rgb}{0.7, 0.7, 0.7}
            
            \begin{tikzpicture}[
             mynode/.style={circle, draw, minimum size=1cm, line width=0.6pt, font=\Large},
        myellipse/.style={ellipse, draw, minimum size=1cm, line width=0.6pt, font=\Large},
        ]
        
            \node[mynode] (p) {$p$};
            
            \node[mynode, below left = 1.5cm of p] (q1) {$x$};

            \node[myellipse, below right = 1.5cm of p] (q2) {$v=x'$};

            \node[mynode, above = 1.5cm of p] (y1) {};

            \node[mynode, above = 1.5cm of y1] (y2) {};

            \node[right = 1.5cm of y1] (n) {};
            
            \node[mynode, above = 0.7cm of n] (y3) {};

            \node[mynode, below = 0.3cm of n] (z) {$z$};

            \draw[-, opacity=1] (p) -- (q2);
            \draw[-, opacity=1] (q1) -- (q2);
            \draw[-, opacity=1] (p) -- (y1);
            \draw[-, opacity=1] (y2) -- (y1);
            \draw[-, opacity=1] (y1) -- (y3);
            \draw[-, opacity=1] (y1) -- (z);

            \draw [rounded corners=3mm, orange, fill=orange, fill opacity=0.1] (-3, 6) -- node [left, midway, scale = 1.8, opacity = 1]  {{$Y'$}} (-3, -1) -- (4.5, -1) -- (4.5, 6) -- cycle;

            \draw [rounded corners=3mm, blue, fill=blue, fill opacity=0.1] (-3, 0.8) -- node [left, midway, scale = 1.8, opacity = 1]  {{$\Star^Q_{x'}$}} (-3, -3) -- (4.5, -3) -- (4.5, 0.8) -- cycle;
            
            \end{tikzpicture}
            }
            \caption{\small\sf $Y' \comp \Star^Q_{x'}$}
            %\label{fig: modification three prime}
            \end{subfigure}
        %%%%%%%%%%%%%%%%%%%%%%%%%%%%%%%%%%%%%%%%
        \end{tabular}
            \caption{\small\sf Illustration for the case of $x\neq p$ and $x'\neq p$.
            %Here $v=x'$. Relative to $z$, the three configurations give distances $d+2$, $d+1$, and $d$, respectively. Hence, at least one of the assumed compatible extensions must violate its prescribed range.
            }
            \label{fig: modifications prime 1}
        \end{figure}
%%%%%%%%%%%%%%%%%%%%%%%%%%%%%%%

%%%%%%%%%%%%%%%%%%%%%%%%%%%%%
\begin{figure}[t]
    \centering
\begin{tabular}{c@{\hspace{20pt}}c@{\hspace{20pt}}c}
%%%%%%%%%%%%%%%%%%%%%%%%%%%%%%%%%%%%%%%%
    \begin{subfigure}{.27\textwidth}
            \centering
            \resizebox{1\textwidth}{!}{
            \tikzset{
            myptr/.style={-{Stealth[scale=1.5]}},
            }
            
            \definecolor{gr}{rgb}{0.7, 0.7, 0.7}
            
            \begin{tikzpicture}[
             mynode/.style={circle, draw, minimum size=1cm, line width=0.6pt, font=\Large},
        myellipse/.style={ellipse, draw, minimum size=1cm, line width=0.6pt, font=\Large},
        ]
        
            \node[myellipse] (p) {$x'=p$};
            
            \node[mynode, below left = 1.5cm of p] (q1) {$x$};

            \node[mynode, below right = 1.5cm of p] (q2) {$v$};

            \node[mynode, above = 1.5cm of p] (y1) {};

            \node[mynode, above = 1.5cm of y1] (y2) {};

            \node[right = 1.5cm of y1] (n) {};
            
            \node[mynode, above = 0.7cm of n] (y3) {};

            \node[mynode, below = 0.3cm of n] (z) {$z$};

            \draw[-, opacity=1] (p) -- (q1);
            \draw[-, opacity=1] (q1) -- (q2);
            \draw[-, opacity=1] (p) -- (y1);
            \draw[-, opacity=1] (y2) -- (y1);
            \draw[-, opacity=1] (y1) -- (y3);
            \draw[-, opacity=1] (y3) -- (z);

            \draw [rounded corners=3mm, orange, fill=orange, fill opacity=0.1] (-3.5, 6) -- node [left, midway, scale = 1.8, opacity = 1]  {{$Y$}} (-3.5, -1) -- (4, -1) -- (4, 6) -- cycle;

            \draw [rounded corners=3mm, blue, fill=blue, fill opacity=0.1] (-3.5, 0.8) -- node [left, midway, scale = 1.8, opacity = 1]  {{$\Star^Q_x$}} (-3.5, -3) -- (4, -3) -- (4, 0.8) -- cycle;
            
            \end{tikzpicture}
            }
            \caption{\small\sf $Y \comp \Star^Q_x$}
            %\label{fig: modification one prime}
            \end{subfigure}
        %%%%%%%%%%%%%%%%%%%%%%%%%%%%%%%%%%%%%%%%
        &
        %%%%%%%%%%%%%%%%%%%%%%%%%%%%%%%%%%%%%%%%
            \begin{subfigure}{.27\textwidth}
            \centering
            \resizebox{1\textwidth}{!}{
            \tikzset{
            myptr/.style={-{Stealth[scale=1.5]}},
            }
            
            \definecolor{gr}{rgb}{0.7, 0.7, 0.7}
            
            \begin{tikzpicture}[
             mynode/.style={circle, draw, minimum size=1cm, line width=0.6pt, font=\Large},
        myellipse/.style={ellipse, draw, minimum size=1cm, line width=0.6pt, font=\Large},
        ]
        
            \node[myellipse] (p) {$x'=p$};
            
            \node[mynode, below left = 1.5cm of p] (q1) {$x$};

            \node[mynode, below right = 1.5cm of p] (q2) {$v$};

            \node[mynode, above = 1.5cm of p] (y1) {};

            \node[mynode, above = 1.5cm of y1] (y2) {};

            \node[right = 1.5cm of y1] (n) {};
            
            \node[mynode, above = 0.7cm of n] (y3) {};

            \node[mynode, below = 0.3cm of n] (z) {$z$};

            \draw[-, opacity=1] (p) -- (q1);
            \draw[-, opacity=1] (q1) -- (q2);
            \draw[-, opacity=1] (p) -- (y1);
            \draw[-, opacity=1] (y2) -- (y1);
            \draw[-, opacity=1] (y1) -- (y3);
            \draw[-, opacity=1] (y1) -- (z);

            \draw [rounded corners=3mm, orange, fill=orange, fill opacity=0.1] (-3.5, 6) -- node [left, midway, scale = 1.8, opacity = 1]  {{$Y'$}} (-3.5, -1) -- (4, -1) -- (4, 6) -- cycle;

            \draw [rounded corners=3mm, blue, fill=blue, fill opacity=0.1] (-3.5, 0.8) -- node [left, midway, scale = 1.8, opacity = 1]  {{$\Star^Q_x$}} (-3.5, -3) -- (4, -3) -- (4, 0.8) -- cycle;
            
            \end{tikzpicture}
            }
            \caption{\small\sf $Y' \comp \Star^Q_x$}
            %\label{fig: modification two prime}
            \end{subfigure}
        %%%%%%%%%%%%%%%%%%%%%%%%%%%%%%%%%%%%%%%%
         &
        %%%%%%%%%%%%%%%%%%%%%%%%%%%%%%%%%%%%%%%%
            \begin{subfigure}{.27\textwidth}
            \centering
            \resizebox{1\textwidth}{!}{
            \tikzset{
            myptr/.style={-{Stealth[scale=1.5]}},
            }
            
            \definecolor{gr}{rgb}{0.7, 0.7, 0.7}
            
            \begin{tikzpicture}[
             mynode/.style={circle, draw, minimum size=1cm, line width=0.6pt, font=\Large},
        myellipse/.style={ellipse, draw, minimum size=1cm, line width=0.6pt, font=\Large},
        ]
        
            \node[myellipse] (p) {$x'=p$};
            
            \node[mynode, below left = 1.5cm of p] (q1) {$x$};

            \node[mynode, below right = 1.5cm of p] (q2) {$v$};

            \node[mynode, above = 1.5cm of p] (y1) {};

            \node[mynode, above = 1.5cm of y1] (y2) {};

            \node[right = 1.5cm of y1] (n) {};
            
            \node[mynode, above = 0.7cm of n] (y3) {};

            \node[mynode, below = 0.3cm of n] (z) {$z$};

            \draw[-, opacity=1] (p) -- (q2);
            \draw[-, opacity=1] (p) -- (q1);
            \draw[-, opacity=1] (p) -- (y1);
            \draw[-, opacity=1] (y2) -- (y1);
            \draw[-, opacity=1] (y1) -- (y3);
            \draw[-, opacity=1] (y1) -- (z);

            \draw [rounded corners=3mm, orange, fill=orange, fill opacity=0.1] (-3.5, 6) -- node [left, midway, scale = 1.8, opacity = 1]  {{$Y'$}} (-3.5, -1) -- (4, -1) -- (4, 6) -- cycle;

            \draw [rounded corners=3mm, blue, fill=blue, fill opacity=0.1] (-3.5, 0.8) -- node [left, midway, scale = 1.8, opacity = 1]  {{$\Star^Q_{x'}$}} (-3.5, -3) -- (4, -3) -- (4, 0.8) -- cycle;
            
            \end{tikzpicture}
            }
            \caption{\small\sf $Y' \comp \Star^Q_{x'}$}
            %\label{fig: modification three prime}
            \end{subfigure}
        %%%%%%%%%%%%%%%%%%%%%%%%%%%%%%%%%%%%%%%%
        \end{tabular}
            \caption{\small\sf Illustration for the case of $x\neq p$ and $x'= p$.
            %The vertex $v$ is chosen outside $\{x,p\}$. Centering the last star at $p$ shortens the $v$-to-$z$ distance from $d+2$ to $d$, again producing three values that cannot all lie in a range of width one.
            }
            \label{fig: modifications prime 2}
        \end{figure}
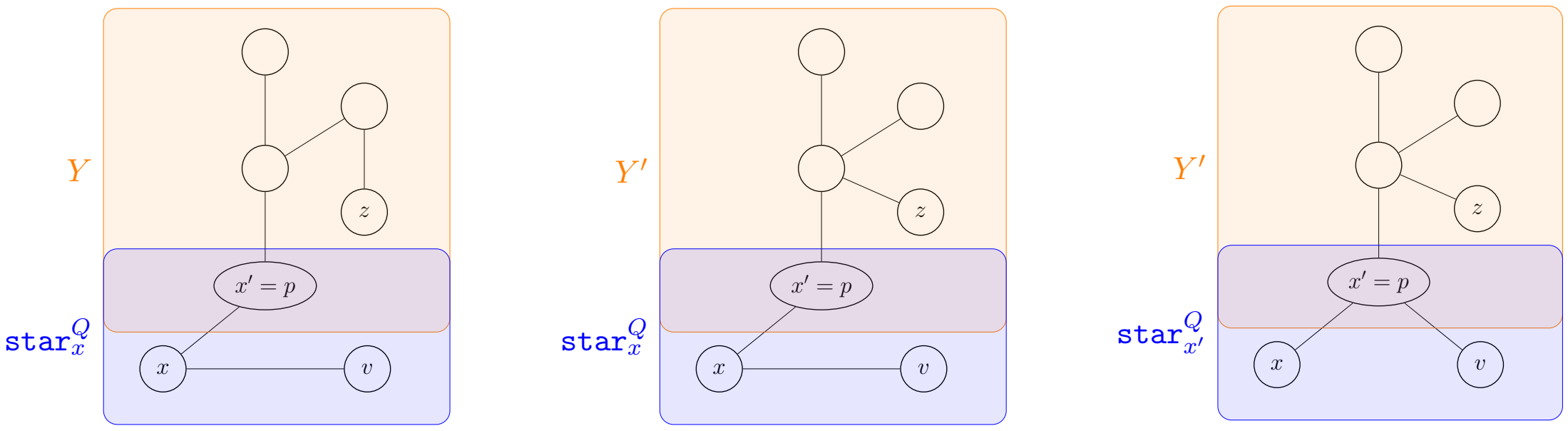
%%%%%%%%%%%%%%%%%%%%%%%%%%%%%%%

Again, we obtain a contradiction to the assumption that all the involved configurations are compatible.
\end{itemize}
%The lemma follows.
Thus, depending on whether $x=p$ or $x\neq p$, we obtain either $|S_Y^Q|=1$ or $|S_{Y'}^Q|=1$, respectively, contradicting the assumptions of the lemma.
\end{proof}

Note that $|\CC'| = \sum_{Y \in \CC} |S^Q_Y|$. 
%dror{Make this an observation?}
%igor{We only use this fact in one place, so I do not think we should. However, we probably should move this fact after the lemma to the place where it is used. Let me know if you agree.}
%dror{I agree.}
Indeed, by the definition of $\Fuse$, every $Z\in\CC'$ equals $Y\comp\Star^Q_x$ for some $Y\in\CC$ and $\Star^Q_x\in S^Q_Y$, which means that $|\CC'|\le\sum_{Y\in\CC}|S^Q_Y|$. Conversely, since $|\cV\cap Q|=1$, the pair is recoverable from $Z$: $Y=Z[\cV]$ and $\Star^Q_x=Z[Q]$. Hence distinct pairs yield distinct elements, and equality holds.
Since $|\cV \cap Q| = 1$, it follows that $Y = Y'[\cV]$ and $\Star^Q_x = Y'[Q]$, so different pairs of $Y$ and $\Star^Q_x$ lead to different configurations in $\CC'$ implying $|\CC'| = \sum_{Y \in \CC} |S^Q_Y|$.

Lemma \ref{lem: configs intersection} then implies that
$$|\CC'| ~=~ \sum_{\substack{Y \in \CC\\ |S^Q_Y| = 1}} |S^Q_Y| + \sum_{\substack{Y \in \CC\\ |S^Q_Y| \ge 2}} |S^Q_Y| 
~\le~ |\CC| + |\bigcup_{\substack{Y \in \CC\\ |S^Q_Y| \ge 2}} S^Q_Y| 
~\le~ |\CC| + |Q|.$$
(The first inequality follows since in the first sum each of the summands is 1, 
%dror{why?}
%igor{The Lemma is equivalent to "If $|S^Q_Y| \ge 2$ and $|S^Q_{Y'}|\ge 2$, then $S^Q_{Y} \cap S^Q_{Y'} = \emptyset$". I suppose it is better to rewrite it this way.}
and in the second sum the sets $S^Q_Y$ are mutually disjoint by \Cref{lem: configs intersection}.)

We have thus established the following central characterization. 
\begin{lemma}
\label{lem: CC growth}
Let $Q$ be a maximal clique and $\cV \subset V$, such that $\cV\cap Q \neq \emptyset$. Let $\CC$ be a set of compatible configurations on a vertex set $\cV$ and let $\CC' =  \Fuse(\CC,Q)$. If $|Q \cap \cV| \not= 2$, then $|\CC'| \le |\CC| + |Q|$.
\end{lemma}

\begin{figure}[t]
\centering
\resizebox{0.5\textwidth}{!}{
\begin{tikzpicture}[
        mynode/.style={circle, draw, minimum size=0.8cm, line width=0.6pt}
    ]

% y config
\node[mynode] at (0, 0) (yu) {};

\node[mynode, below left = 2cm of yu] (yl) {$u$};

\node[mynode, below right = 2cm of yu] (yr) {$v$};

\draw[-, opacity=1] (yl) -- (yu);
\draw[-, opacity=1] (yl) -- (yr);

\draw [rounded corners=3mm, orange, fill=orange, fill opacity=0.1] (-3, -3) -- node [left, pos=0.8, opacity = 1]  {{$Y$}} (-3, 0.5) -- (3, 0.5) -- (3, -3) -- cycle;

\draw [rounded corners=3mm, black, 
%fill={}, fill opacity=0
] (-3.2, -2.7) -- node [left, midway, opacity = 1]  {{$S$}} (-3.2, -1.3) -- (3.2, -1.3) -- (3.2, -2.7) -- cycle;

% x_1, x_2, ..., x_m

\node[mynode, below = 2cm of yl] (x2) {$z_2$};

\node[mynode, left = 2cm of x2] (x1) {$z_1$};

\node[right = 2cm of x2] (dots) {$\ldots$};

\node[mynode, right = 2cm of dots] (xm) {$z_t$};

\draw[-, opacity=1] (x1) -- (yl);
\draw[-, opacity=1] (x1) -- (yr);
\draw[-, opacity=1] (x2) -- (yl);
\draw[-, opacity=1] (x2) -- (yr);
\draw[-, opacity=1] (xm) -- (yl);
\draw[-, opacity=1] (xm) -- (yr);

\end{tikzpicture}
}
\caption{\small\sf An example of exponential growth.
%The edge $uv$ is contained in every clique $Q_i=\{u,v,z_i\}$. Each new vertex $z_i$ may be attached to either $u$ or $v$. The ranges prescribed above allow distance $2$ between two vertices attached to the same endpoint and distance $3$ between vertices attached to different endpoints, so all $2^t$ center choices remain compatible.
}
\label{fig: exp growth}
\end{figure}
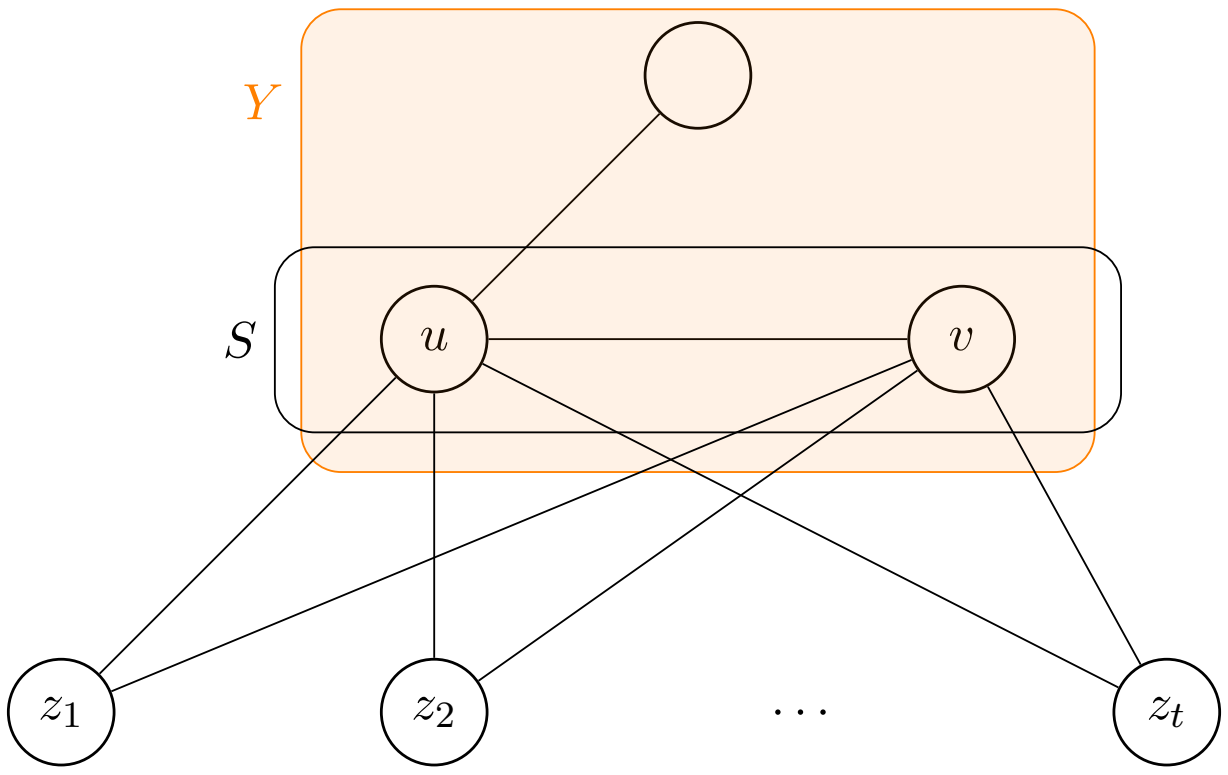

\paragraph*{Bad example.}
\label{par: bad example}
Next, we complement the lemma by showing an example where the case $|Q \cap \cV| = 2$ leads to exponential growth of $\CC$. Consider the subgraph of $G_M$ drawn in \Cref{fig: exp growth}, with compatible configuration $Y$ and cliques $Q_i = \{u, v, z_i\}$ (so $S=Q_i\cap\cV=\{u,v\}$) for $i = 1, \ldots, t$. Let $uv$ be an edge of $Y$, and let
$V=V(Y)\cup\{z_1,\ldots,z_t\}$.
The complete distance specification is defined as follows.
For every $a,b\in V(Y)$, set $m_{a,b}=[\dist_Y(a,b),\,\dist_Y(a,b)]$. For every $i\in\{1,\ldots,t\}$ and every $a\in V(Y)$, set
$m_{z_i,a}=[1+\min\{\dist_Y(u,a),\dist_Y(v,a)\},\ 2+\min\{\dist_Y(u,a),\dist_Y(v,a)\}]$.
Finally, set $m_{z_i,z_j}=[2,3]$ for every $1\le i<j\le t$.
In particular, $m_{z_i,u}=m_{z_i,v}=1$, so $Q_i=\{u,v,z_i\}$ is a maximal clique of $G_M$. Attaching each $z_i$ to either $u$ or $v$ preserves every prescribed range: its distance to a vertex $a\in V(Y)$ is one of the two consecutive values,
$1+\dist_Y(u,a)$ and $1+\dist_Y(v,a)$,
while the distance between $z_i$ and $z_j$ is $2$ when they are attached to the same endpoint and $3$ otherwise. Hence, the choices for the vertices $z_1,\ldots,z_t$ are independent. 
All the configurations $Y \comp \Star^{Q_i}_x$ for $i = 1, \ldots, t$ and $x\in\{u,v\}$, and subsequently, all the $2^t$ configurations $Y \comp \Star^{Q_1}_{x_1} \comp \Star^{Q_2}_{x_2} \comp \ldots \comp \Star^{Q_{t}}_{x_t}$ with $x_1, x_2, \ldots, x_t \in \{u,v\}$, are compatible, and enter $\CC$. 

%%%%%%%%%%%%%%%%%%%%%%%%%%%%%%%%%%%%%%%%%%%%%%
%%%%%%%%%%%%%%%%%%%%%%%%%%%%%%%%%%%%%%%%%%%%%%

Our main technical contribution, presented in the next section, involves developing tools for handling this type of uncontrolled growth.

%%%%%%%%%%%%%%%%%%%%%%%%%%%%%%%%%%%
\section{Polynomial-Time Algorithm}
\label{sec:poly-alg}

We now describe the modifications needed to control the exponential growth described above and obtain a polynomial-time algorithm, 
named $\PolynomialAlgo$. 
The high-level structure of the algorithm remains the same: 
start from an arbitrary vertex and then process extension edges and the corresponding maximal cliques one by one. 
The new ingredient is to split the explored part of $G_M$ (configurations $\CC$ over vertices $\cV$) into two parts. 
The first part is represented by a set $\BASE$ of compatible configurations over a base vertex set $\Vbase$ 
corresponding to $\cV$ in the exponential algorithm. 
It contains the compatible configurations obtained after processing the cliques that do not cause exponential growth, in particular cliques $Q$ with $|Q\cap\Vbase| \neq 2$, as guaranteed by \Cref{lem: CC growth}. Whenever such a clique is encountered, the algorithm proceeds as in the exponential algorithm, setting $\Vbase \gets \Vbase\cup Q$ and $\BASE\gets \Fuse(\BASE, Q)$. The remaining difficulty is to handle a problematic clique
%\footnote{Throughout this section, $Q$ denotes an arbitrary maximal clique being processed, whereas $\pQ$ is reserved for a problematic maximal clique satisfying $|\pQ\cap\Vbase|=2$.} 
$\pQ$ satisfying $|\pQ \cap \Vbase| = 2$. 
In this case, the algorithm attempts to pinpoint the possible configurations $T[\pQ]$ that can appear in a realizing tree $T$ by extending the problematic configurations over the clique $\pQ$ with new vertices. However, this attempt might fail. 
If that happens, then the algorithm keeps the generated extension configurations 
(of which there's only one per each of the two alternatives, as mentioned earlier) 
in the \emph{augmentation set} $\AUG$ and their vertices in $\Vaug$ to be resolved in later stages. 

%%%%%%%%%%%%%%%%%%%%%%%%%%%%%%%%%%%%%%%%%%
\subsection{Augmentation sets}

The preceding discussion already narrows the range of possibilities. Let $\pQ \cap \Vbase = \{u, v\}$. By \Cref{obs: center in intersection}, only two configurations over $\pQ$ are possible, revolving around the center vertices $u$ and $v$, namely, $\Star^{\pQ}_u$ and $\Star^{\pQ}_v$. If these two possibilities can be reduced to a single configuration, then this configuration can be composed with every configuration in $\BASE$ without causing any growth. Our approach is therefore to greedily extend $\Star^{\pQ}_u$ and $\Star^{\pQ}_v$ until either one of them is disqualified or no vertices for further extension are left. In the former case, the problem is resolved. In the latter case, the problem is not \emph{resolved} but rather \emph{deferred}: the resulting pair of configurations is stored temporarily in the augmentation set\footnote{This set is therefore a set of \emph{pairs} of configurations rather than individual configurations} $\AUG$, with their vertices stored in $\Vaug$. (Note that every pair contains the two center vertices of the problematic clique that created it, so $\Vaug$ may overlap $\Vbase$.)

To handle the task of resolving the status of the extension configurations of $\AUG$, the algorithm makes use of two procedures, named $\ExtendPinpoint$ and $\TwoSat$. The properties required of these procedures are summarized in the next two subsections, and an overview of the algorithm is given in the following subsection.

\paragraph*{Maintained invariants.}
Our correctness analysis relies on the fact (proved later on) that the algorithm maintains the following soundness and completeness invariants.

At the end of every completed iteration of the main algorithm:
\begin{enumerate}[label=(I\arabic*)]
\item All configurations in $\BASE$ are compatible and have the common vertex set $\Vbase$. 
\item The set $\AUG$ is a set of \emph{twin configurations,} $\Twin_j=\{Y_j,\widetilde Y_j\}$, 
      where the two members of every twin are compatible and have the same vertex set; 
      $\Vaug$ is the union of these twin sets. 
      
      The sets $\Vbase$ and $\Vaug$ need not be disjoint. 
      In particular, every twin intersects $\Vbase$ in at least the two center vertices of the problematic clique that created it. 
\item For every realizing tree $T$, there are configurations $Y\in\BASE$ and $Y_j'\in\Twin_j$ such that
\begin{align*}
T[\Vbase] & =Y &
& \text{and} &
T[\Vbase\cup\Vaug] & = Y\comp Y_1'\comp\cdots\comp Y_t'
~.
\end{align*}
\end{enumerate}
The significance of these invariants, and particularly Invariant (I3), 
is that they guarantee that if $\BASE$ becomes empty, then no realizing tree exists.

%%%%%%%%%%%%%%%%%%%%%%%%%%%%%%%%%%%%%%%%%%
\subsection{The specification of Procedure \ExtendPinpoint}

The procedure performing the extension task, named $\ExtendPinpoint$, receives the problematic clique $\pQ$ and the sets $\Vbase,\Vaug$ as input, and returns a vertex set $\Vext$ together with a set $\Ext=\{Y_1,Y_2,\ldots\}$ of extension configurations, which are all over the same vertex set, i.e., $V(Y_i)=\Vext$ for every $i$. The procedure is described in the next section; for now, we use it as a black box, relying only on the assumption that it satisfies the following properties:

\paragraph*{Resolution properties.}
\begin{enumerate}[label=\textbf{P.\arabic*}]
\item \label{property 1} 
      $\pQ \subseteq \Vext$.

\item \label{property 2} 
      If $T[\Vbase]$ is compatible, then $T[\Vext] \in \Ext$ for any realizing tree $T$.

\item \label{property 3} 
      The number of extensions $|\Ext|$ is either one or two.

\item \label{property 4} 
      If $|\Ext| = 2$, then there is no extension edge $(w, w') \in E_M$ such that 
      $w \in \Vext \setminus \Vbase$ and $w' \in V \setminus (\Vaug \cup \Vbase \cup \Vext)$.
\end{enumerate}

%dror{P4 must get an explanation, since it is surprising and also very important}
%igor{I added a highlighted sentence. I guess the "surprising" part might be the exact equality $|\Ext| = 2$. But it is just implication of \ref{property 3} that $|\Ext|$ is always $1$ or $2$. We can write $|\Ext| \ge 2$ to make it look less magical. Let me know if you agree.}
%dror{This is not the surprising part for me. The surprising part is that one need not check extension edges where $w \in \Vext \setminus \Vbase$. So I like the sentence you added, but I would add more.}
%igor{I think I still do not quite understand what you mean. I added some more text on why edges from $\Vbase$ are not processed.}
If both possible centers $u,v$ of $\pQ$ are eliminated, 
then Procedure $\ExtendPinpoint$ returns the distinguished infeasibility signal $\langle\emptyset,\emptyset\rangle$, 
certifying that there is no realizing tree $T$ for which $T[\Vbase]$ is compatible. 

The following key lemma establishes that if the returned pair $\langle\Vext,\Ext\rangle$ is nonempty, then it
satisfies Properties \ref{property 1}--\ref{property 4} above.
The proof of this lemma is given at the end of \Cref{sec: aug set}.

\begin{lemma}
\label{lem:extend-and-pinpoint-properties}
For any sets $\Vbase, \Vaug$ and problematic clique $\pQ$ (i.e., $|\pQ \cap \Vbase| = 2$), 
Procedure $\ExtendPinpoint(\pQ, \Vbase, \Vaug)$ either returns the infeasibility signal $\langle\emptyset,\emptyset\rangle$, 
or returns a set of vertices $\Vext$ and a set of compatible configurations $\Ext$ over these vertices, 
satisfying the resolution properties \ref{property 1} to \ref{property 4}.
\end{lemma}

The condition that $T[\Vbase]$ is compatible, used in Property \ref{property 2}, is technical and as we later show, 
is always satisfied during the execution. 
Properties \ref{property 3} and \ref{property 4} deserve some discussion, 
as they are a bit surprising and rather crucial to our ensuing analysis.
Property \ref{property 4} ensures that all extension possibilities are explored before giving up and returning several configurations. Exploring edges coming from $\Vbase$ could lead to exponential growth, 
as was shown previously in the example in \Cref{fig: exp growth}, 
so these edges are processed later by the main algorithm. However, as we will show later, 
edges coming from $\Vext \setminus \Vbase$ could not cause such growth, so the procedure processes all such edges. 
The most important part of the lemma is Property \ref{property 3}; 
a significant part of \Cref{sec: aug set} is devoted to proving that the proposed Procedure $\ExtendPinpoint$ satisfies it. 
Using this property, a problematic clique is processed in one of three ways:
\begin{itemize}
    \item If $\ExtendPinpoint$ returns the infeasibility signal, then the algorithm returns $\emptyset$.
    \item If the extension set $\Ext$ of a problematic clique consists of a single configuration $Y'$, then there is no threat of exponential growth, and we add this configuration to $\BASE$ and its vertex set $\Vext=V(Y')$ to $\Vbase$:
    \begin{align*}
          \BASE & \gets \{Y \comp Y' \mid Y \in \BASE,~Y'\in \Ext,~ \text{$Y \comp Y'$ is compatible}\}~,\\
          \Vbase & \gets \Vbase \cup \Vext~.
    \end{align*}
    \item If the extension set consists of two configurations, $\Ext=\{Y'_1,Y'_2\}$, we call them \emph{twin configurations}, denote $\Twin = \Ext$, add this pair to the augmentation set $\AUG$ and $\Vext=V(Y'_1)=V(Y'_2)$ to $\Vaug$:
    \begin{align*}
        \AUG &\gets \AUG \cup \{\Twin\}~, 
    \\ \Vaug &\gets \Vaug \cup \Vext.
    \end{align*}
\end{itemize}
The fact that every problematic clique contributes at most two possible extensions allows us to combine the deferred choices using a $\twosat$ algorithm, as discussed next.

%%%%%%%%%%%%%%%%%%%%%%%%%%%%%%%%%%
\subsection{The specification of Procedure \TwoSat}

After the main loop of Algorithm $\PolynomialAlgo$, it remains to combine the configurations from $\AUG$ and $\BASE$. For this task we use another black-box procedure, named $\TwoSat$, which is described in \Cref{sec:2sat alg}. It is invoked only once all the vertices of $V$ are explored. It then takes as input a configuration $Y \in \BASE$ and the set of twins $\AUG$, and returns either a set containing a single compatible configuration $Y'$ for the entire $V$ or the empty set $\emptyset$. Its properties are summarized by the following lemma, whose proof is given in Section \ref{sec:2sat alg}.

\begin{lemma}\label{lem: 2sat property}
Let $Y \in \BASE$ and $\AUG = \{\Twin_1, \ldots, \Twin_t\}$. Then $\TwoSat(Y, \AUG)$ returns a set containing a single compatible configuration if and only if there exist configurations $Y'_i \in \Twin_i$ for every $i = 1, \ldots, t$, such that $Y \comp Y'_1 \comp \ldots \comp Y'_t$ is compatible; when $Y'_1,\ldots,Y'_t$ exist, the returned configuration is such a composition, and otherwise, the procedure returns $\emptyset$.
\end{lemma}

%%%%%%%%%%%%%%%%%%%%%%%%%%%%%%%%%%%%%%%%%%%%%%%%%%
\subsection{Algorithm description}

We next describe in detail the polynomial-time algorithm $\PolynomialAlgo$ (whose formal code is given as \Cref{algo: poly}).
The algorithm is obtained by integrating Procedure $\ExtendPinpoint$ (\Cref{algo: extend and pinpoint}) 
into the initial exponential algorithm $\ExponentialAlgo$ (\Cref{algo: exp}).
Algorithm $\PolynomialAlgo$ maintains the sets $\Vbase$ and $\BASE$, 
together with the new sets $\Vaug$ and $\AUG$. 
The sets $\Vbase$ and $\Vaug$ contain the vertices that currently participate in configurations in $\BASE$ and $\AUG$, respectively. 
Starting with an arbitrary vertex $v$, the algorithm initializes $\Vbase = \{v\}$ and $\BASE = \{(\{v\}, \emptyset)\}$, 
while $\AUG$ and $\Vaug$ are initially empty. 

In each iteration, the algorithm picks an extension edge $(w,w') \in E_M$ where $w \in \Vbase$ and $w' \in V\setminus(\Vaug \cup \Vbase)$, and an arbitrary clique $Q \in MQ(w,w')$, and proceeds according to one of two cases:
\begin{itemize}
\item $|Q \cap \Vbase| \neq 2$: In this case, the sets $\BASE$ and $\Vbase$ are updated as in $\ExponentialAlgo$, setting
%\begin{align*}
$\Vbase \gets \Vbase \cup Q$ and $\BASE\gets\Fuse(\BASE,Q)$
%= \{Y \comp \Star^Q_x \mid Y \in \BASE, x \in Q, \text{$Y \comp \Star^Q_x$ is compatible}\}.
%\end{align*}
(Steps \ref{TR:Step 6} - \ref{TR:Step 7}).

\item $|Q \cap \Vbase| = 2$: In this case, the algorithm encounters a problematic clique $Q$ and runs $\ExtendPinpoint(Q, \Vbase, \Vaug)$ (Step \ref{TR:Step 10}). Three sub-cases may arise:
\begin{itemize}
\item 
If the procedure returns the infeasibility signal, then $\PolynomialAlgo$ returns $\emptyset$. 
\item 
If the procedure pinpoints a single non-empty compatible configuration $Y'$ (i.e., $\Ext = \{Y'\}$), then $\PolynomialAlgo$ integrates it into $\BASE$ by combining it with every configuration $Y\in\BASE$ (Steps \ref{TR:Step 11}-\ref{TR:Step 12}). 
\item 
Otherwise, $\ExtendPinpoint$ returns an extension set $\Ext$ of size two. In this case $\PolynomialAlgo$ defers the choice by adding this pair to $\AUG$ (Steps \ref{TR:Step 14}-\ref{TR:Step 15}). 
\end{itemize}
\end{itemize}

After the loop terminates, 
%$\PolynomialAlgo$ checks whether the entire graph $G_M$ has been explored. 
% If not, then $G_M$ is disconnected, and the $\TrangeRtwo$ instance has no feasible solution (see \Cref{lem:graph_connectivity}). 
%dror{Again, we can assume that $G_M$ is connected.}
%If the entire graph has been explored, then 
it remains to combine the configurations in $\AUG$ and $\BASE$ (see \Cref{lem: tree restriction}). This is done by Procedure $\TwoSat$, described in \Cref{sec:2sat alg}, whose properties are summarized in \Cref{lem: 2sat property}. If every call to $\TwoSat$ returns $\emptyset$, then $\PolynomialAlgo$ also returns $\emptyset$. The running time of the algorithm is analyzed in \Cref{sec:complexity}.

%%%%%%%%%%%%%%%%%%%%%%%%%%%%%%%
\begin{algorithm}[ht!]
\caption{$\PolynomialAlgo$}
\label{algo: poly}
\DontPrintSemicolon
Pick an arbitrary vertex $v \in V$, $\Vbase \gets \{v\}$ and $\BASE \gets \{(\{v\}, \emptyset)\}$ \\
$\AUG \gets \emptyset$, $\Vaug \gets \emptyset$ \\
\While{
%there is $w' \in V \setminus (\Vbase \cup \Vaug)$, $w \in \Vbase$, $(w, w') \in E_M$
$E_M[\Vbase, V \setminus (\Vbase \cup \Vaug)] \neq \emptyset$}{
    Choose an arbitrary $(w,w') \in E_M[\Vbase, V \setminus (\Vbase \cup \Vaug)]$\\
    \label{TR:Step 3}
    Choose an arbitrary $Q \in MQ(w, w')$ \\
    \label{TR:Step 4}
    \If{$|Q \cap \Vbase| \neq 2$}{ 
        $\BASE \gets \Fuse(\BASE,Q) = \{\text{compatible }Y \comp \Star^Q_x \mid Y \in \BASE, x \in Q\}$ \\
        \label{TR:Step 6}
        \textbf{if} $\BASE=\emptyset$ \textbf{then return} $\emptyset$ \\
        $\Vbase \gets \Vbase \cup Q$
        \label{TR:Step 7}
    } \Else {
        $\langle \Vext,~ \Ext\rangle = \ExtendPinpoint(Q, \Vbase, \Vaug)$ 
        \label{TR:Step 10}
        \\
        \textbf{if} $\Ext=\emptyset$ \textbf{then return} $\emptyset$ \\
        \If{$|\Ext| = 1$}{
        $\BASE \gets 
        \{\text{compatible } Y \comp Y' \mid Y \in \BASE,~Y'\in \Ext\}$ 
        %\{Y \comp Y' \mid Y \in \BASE,~Y'\in \Ext,~ \text{$Y \comp Y'$ is compatible}\}$ 
        \\
        \label{TR:Step 11}
        \textbf{if} $\BASE=\emptyset$ \textbf{then return} $\emptyset$ \\
        $\Vbase \gets \Vbase \cup \Vext$
         \label{TR:Step 12}
        }
        \If{$|\Ext| = 2$}{
        $\AUG \gets \AUG \cup \{\Ext\}$ \\
        \label{TR:Step 14}
        $\Vaug \gets \Vaug \cup \Vext$ \\ 
        \label{TR:Step 15}
        }
    }
}
    $\mathcal{R}\gets \bigcup_{Y' \in \BASE}\TwoSat(Y', \AUG)$ \\
    \lIf{$\mathcal{R}\neq\emptyset$}{
        \textbf{return any} $Y\in\mathcal{R}$ 
    } \lElse {
       \textbf{return} $\emptyset$
    }
\end{algorithm}
%%%%%%%%%%%%%%%%%%%%%%%%%%%%%%%%%%

% Figure on schematic flow of algorithm - omitted for now:
%\input schematic-figure-for-alg-structure-omitted.tex

We next define the following notation for the intermediate objects maintained by the algorithm. 
Let $\BASE_i$, $\AUG_i$, $\Vaug_i$ and $\Vbase_i$ denote the sets $\BASE$, $\AUG$, $\Vaug$ and $\Vbase$, 
respectively, at the end of iteration $i$ of $\PolynomialAlgo$.
The sets $\BASE$ and $\Vbase$ are updated together during Steps~{\ref{TR:Step 6}}, {\ref{TR:Step 7}} and {\ref{TR:Step 11}}, {\ref{TR:Step 12}} of \Cref{algo: poly}. Moreover, $\BASE$ is updated only with compatible configurations. Hence, for every iteration $i$ and every configuration $Y \in \BASE_i$, the configuration $Y$ is compatible and $V(Y) = \Vbase_i$.
Analogously, $\AUG$ and $\Vaug$ are updated together during Steps \ref{TR:Step 14} and \ref{TR:Step 15}. For every iteration $i$, the augmentation set has the form $\AUG_i = \{\Twin_1, \ldots, \Twin_t\}$, where $\Twin_j = \{Y_j, Y'_j\}$ for every $j$. By \Cref{lem:extend-and-pinpoint-properties}, both $Y_j$ and $Y'_j$ are compatible, $V(Y_j) = V(Y'_j)$, and $\bigcup_{j=1}^t V(Y_j) = \Vaug_i$.

Every iteration processes a new maximal clique $Q_i$. If the clique is not problematic, then it is fused directly into $\BASE$. If the clique is problematic, then $\ExtendPinpoint$ either reduces it to a single configuration, which is then added to $\BASE$, or produces a pair of twin configurations that cannot be extended further and is therefore stored in $\AUG$. 
These update cases preserve the invariants (I1)--(I3) stated at the beginning of this section.

%%%%%%%%%%%%%%%%%%%%%%%%%%%%%%%%%%%
\subsection{Correctness analysis}

The correctness of $\PolynomialAlgo$ is established in three steps. 
We first establish the soundness invariants (I1)-(I2) of every maintained and returned configuration. 
We then prove the completeness invariant (I3) for a fixed realizing tree. 
Finally, we prove termination and verify that every failure path returns $\emptyset$ only when no realizing tree exists.

\paragraph*{Soundness.}
We show that the algorithm maintains invariants (I1)-(I2), implying that it never retains an incompatible configuration. First we show that after the main loop all the vertices are explored.

\begin{lemma}
\label{lem:graph_connectivity}
$V = \Vaug \cup \Vbase$ after the loop in $\PolynomialAlgo$
\end{lemma}
\begin{proof}
Assume $V \neq \Vaug \cup \Vbase$ towards contradiction.
%dror{Again, we may assume that $G_M$ is connected.}
Since $G_M$ is connected by initial assumption, there exists an edge $(w,w') \in E_M[\Vaug\cup \Vbase, V \setminus (\Vaug \cup \Vbase)]$. There are two cases to consider:
\begin{itemize}
%\inline $\bullet$ 
\item $w \in \Vbase$: Then $(w,w')$ is an extension edge and should have been considered in the main loop by Step \ref{TR:Step 3}, a contradiction. 
%\inline $\bullet$ 
\item $w \in \Vaug \setminus \Vbase$: Since $\AUG$ and $\Vaug$ are updated only during Steps \ref{TR:Step 14} and \ref{TR:Step 15}, there exist a set $\Vext$ and an extension configuration set $\Ext$ (a twin) over it such that $\Ext \in \AUG$ and $w \in \Vext$. Since $\Ext \in \AUG$, we have $|\Ext| = 2$. Consider the iteration in which this twin was created. The sets $\Vbase$ and $\Vaug$ only increase, so the vertex $w'$, which lies outside their final union, also lay outside their union at that iteration. Moreover, $w\notin\Vbase$ at that time, since $w\notin\Vbase$ after the loop. 
Hence, the edge $(w,w')$ violated Property \ref{property 4} when the twin was created, a contradiction.
%dror{Isn't the violation of P4 straightforward?}
%igor{Not quite, because P4 is described in terms of input of Procedure \ExtendPinpoint, i.e. the sets $\Vaug$ and $\Vbase$ that were received by the Procedure in particular point of the Algorithm \ref{algo: poly}. But these sets change during the algorithm and the Lemma considers the sets' state after the loop, so we need some additional argumentation.}
%dror{OK}
\qedhere
\end{itemize}
\end{proof}

\begin{lemma}
\label{lem:poly_soundness}
For every completed iteration $i$ of $\PolynomialAlgo$, the following properties hold.
\begin{enumerate}[label=\textnormal{(\alph*)},nosep]
\item Every configuration in $\BASE_i$ is compatible.
\item Every member of every twin in $\AUG_i$ is compatible.
\item Every nonempty configuration returned by a call to $\TwoSat(Y,\AUG_i)$, where $Y\in\BASE_i$, is compatible.
\end{enumerate}
Consequently, every nonempty output of $\PolynomialAlgo$ is a realizing tree.
\end{lemma}

\begin{proof}
%For Part~(a),
We prove each part separately, starting with Part~(a).
Initially $\BASE_0$ contains the single-vertex tree, which is compatible. 
%dror{What about (b) and (c)?}
%igor{I added a sentance that we start by proving Part~(a)}
A nonproblematic clique is incorporated by $\Fuse$, whose definition retains only compatible compositions. 
In the single-extension case, the update of $\BASE$ likewise retains only compatible compositions. 
The remaining update leaves $\BASE$ unchanged. 
%dror{why?}
%igor{Every time $\BASE$ is updated it is updated with compatible configurations. Of course it will consists of compatible configurations, I do not see what could be the reason of confusion here.}
%dror{I was sure that were trying to prove the three claims by induction, together.}
Hence, Part~(a) follows by induction on the iterations.

Turning to Part~(b), a twin is added to $\AUG$ only when $\ExtendPinpoint$ returns an extension set of size two. 
Both members of this set are compatible by \Cref{lem:extend-and-pinpoint-properties}.
In addition, previously stored twins are not modified, since these twins are non-affected by proceeding advancement steps due to \ref{property 4}.
Part~(b) follows.

Part~(c) follows directly from \Cref{lem: 2sat property}. 

The only nonempty return of $\PolynomialAlgo$ is selected from the union of the configurations returned by $\TwoSat$ and $\Vbase\cup\Vaug=V$ by \Cref{lem:graph_connectivity}. 
Such a configuration is compatible by Part~(c) and spans all of $V$, and hence it is a realizing tree.
\end{proof}

\paragraph*{Completeness.}
We now prove that the algorithm maintains invariant (I3), implying that a fixed realizing tree remains represented by the maintained base and augmentation configurations throughout the execution.

\begin{lemma}
\label{lem: tree restriction}
Consider a realizable instance of $\TrangeRtwo$ and fix a realizing tree $T$. Algorithm $\PolynomialAlgo$ does not return $\emptyset$ during its main loop. Moreover, for every completed iteration $i$, there exist configurations $Y \in \BASE_i$ and $Y_1 \in \Twin_1, \ldots, Y_t \in \Twin_t$ such that $T[\Vbase_i]=Y$ and $T[\Vaug_i \cup \Vbase_i] =Y \comp Y_1 \comp \ldots \comp Y_t$ is compatible, where $\AUG_i = \{\Twin_1, \ldots, \Twin_t\}$.
\end{lemma}
\begin{proof}
We prove simultaneously, by induction on the iterations of the main loop, that the algorithm does not return $\emptyset$ and that the stated restriction invariant holds.
    
Initially $\Vbase_0 = \{v\}$, $\BASE_0 = \{(\{v\}, \emptyset)\}$, $\Vaug_0 = \emptyset$ and $\AUG_0 = \emptyset$, so the base of the induction is clearly satisfied. In particular, $T[\Vbase_0]=(\{v\},\emptyset)$. No failure test is executed during initialization.
    
Now assume the lemma holds for iteration $i$ and consider iteration $i+1$. By the induction hypothesis, there exist configurations $Y \in \BASE_i$ and $Y_1 \in \Twin_1, \ldots, Y_t \in \Twin_t$ such that $T[\Vaug_i \cup \Vbase_i] = Y \comp Y_1 \comp \ldots \comp Y_t$ is compatible. Let $Q_{i+1}$ be the clique processed during this iteration, and consider the following cases.

\begin{itemize}
\item $|Q_{i+1} \cap \Vbase_i| \neq 2$: 
In this case, Step {\ref{TR:Step 7}} of the algorithm sets $\Vbase_{i+1} = \Vbase_i \cup Q_{i+1}$, adds some compatible configurations to $\BASE$, and leaves $\Vaug$ and $\AUG$ unchanged, i.e., $\Vaug_{i+1}=\Vaug_i$ and $\AUG_{i+1}=\AUG_i$.
%dror{why?}
%igor{By definition of a star, I rewrote the sentence a little.}
%dror{I was referring to the previous sentence.}
%igor{By the definition of the algorithm or maybe I just don't understand the question. A branch with $|Q \cap \Vbase| \neq 2$ correspond to non-exponential growth and we do not use augmentation set in this case.}
By \Cref{obs: star} $T[Q_{i+1}] = \Star^{Q_{i+1}}_x$ for some vertex $x \in Q_{i+1}$. 
Note that $Q_{i+1} \cap \Vbase_i$ is non-empty by Steps \ref{TR:Step 3} and \ref{TR:Step 4} of the algorithm. 
By \Cref{obs: compatibility of composition} and the induction hypothesis, 
it follows that $T[\Vaug_i \cup \Vbase_i \cup Q_{i+1}]$ is compatible and
\begin{align*}
T[\Vaug_{i+1} \cup \Vbase_{i+1}] 
~=~ T[\Vaug_i \cup \Vbase_i \cup Q_{i+1}] ~=~ Y\comp Y_1 \comp \ldots \comp  Y_t \comp \Star^{Q_{i+1}}_x~.
\end{align*}
Hence, in order to establish the inductive claim for $i+1$, it remains to prove that $Y \comp \Star^{Q_{i+1}}_x \in \BASE_{i+1}$. Since $T[\Vbase_i] = Y$ is compatible, another application of \Cref{obs: compatibility of composition} implies that $T[\Vbase_{i+1}]=T[\Vbase_i \cup Q_{i+1}] = Y \comp \Star^{Q_{i+1}}_x$ is compatible. Therefore, by Steps \ref{TR:Step 6} and \ref{TR:Step 7}, the induction follows. In particular, $\BASE$ contains this configuration after the $\Fuse$ operation, so the failure test following Step~\ref{TR:Step 6} is not triggered.

\item $|Q_{i+1} \cap \Vbase_i| = 2$: The procedure $\ExtendPinpoint(Q_{i+1}, \Vbase_i, \Vaug_i)$ (\Cref{algo: extend and pinpoint}) is called. Denote its output by $\langle \Vext, \Ext \rangle$. Since $T[\Vbase_i]=Y$ is compatible, the infeasibility guarantee in the specification of $\ExtendPinpoint$ rules out the signal $\langle\emptyset,\emptyset\rangle$. Hence, $\Ext\neq\emptyset$, and the corresponding failure test is not triggered. By Property \ref{property 3}, there are two cases to consider:
\begin{itemize}
    \item[$\diamond$] $|\Ext| = 1$: In this subcase, let $\Ext = \{Y'\}$ and $\Vext=V(Y')$. In this case, Step {\ref{TR:Step 12}} of the algorithm sets $\Vbase_{i+1} = \Vbase_i \cup \Vext$, adds some compatible configurations to $\BASE$, and leaves $\Vaug$ and $\AUG$ unchanged, i.e., $\Vaug_{i+1}=\Vaug_i$ and $\AUG_{i+1}=\AUG_i$. Since $T[\Vbase_i] = Y$ is compatible, Property \ref{property 2} implies that $T[\Vext] = Y'$, and Property \ref{property 1} implies that $\Vext \cap \Vbase_i \neq \emptyset$. As in the previous case, it follows that 
    \begin{align*}
        T[\Vaug_{i+1} \cup \Vbase_{i+1}] = T[\Vaug_i \cup \Vbase_i \cup \Vext] = Y\comp Y_1 \comp \ldots \comp  Y_t  \comp Y'
    \end{align*}
    and $T[\Vbase_{i+1}]=T[\Vbase_i \cup \Vext] = Y \comp Y'$ is compatible. By Steps \ref{TR:Step 11} and \ref{TR:Step 12}, $Y \comp Y' \in \BASE_{i+1}$, and the induction follows. Thus, $\BASE_{i+1}$ is nonempty, so the failure test following Step~\ref{TR:Step 11} is not triggered.
    \item[$\diamond$] $|\Ext| = 2$: In this subcase, let $\Twin_{t+1} = \Ext$. In this case, the algorithm leaves $\Vbase$ and $\BASE$ unchanged, i.e., $\Vbase_{i+1}=\Vbase_i$ and $\BASE_{i+1}=\BASE_i$, but it enlarges $\Vaug$ and $\AUG$, setting $\Vaug_{i+1} = \Vaug_i \cup \Vext$ and $\AUG_{i+1} = \AUG_i\cup \{\Twin_{t+1}\}$. Hence, the equality $T[\Vbase_{i+1}]=Y$ follows directly from the induction hypothesis. By Property \ref{property 2}, $T[\Vext] \in \Twin_{t+1}$; denote this configuration by $Y_{t+1}$. By Property \ref{property 1}, $\Vext \cap \Vbase_i \neq \emptyset$. Therefore, by \Cref{obs: compatibility of composition}, the following configuration is compatible:
    \begin{align*}
        T[\Vaug_{i+1} \cup \Vbase_{i+1}] = T[\Vaug_i \cup \Vbase_i \cup \Vext] = Y \comp Y_1 \comp \ldots \comp Y_t \comp Y_{t+1}~.
    \end{align*}
    By Steps \ref{TR:Step 14} and \ref{TR:Step 15}, $\Twin_{t+1} \in \AUG_{i+1}$. Moreover, $\BASE_{i+1}=\BASE_i$ remains nonempty by the induction hypothesis. Hence, the induction and the lemma follow.
    \qedhere
\end{itemize}
\end{itemize}
\end{proof}

\paragraph*{Termination and totality.}
We verify progress of both loops and account for every return path.

\begin{lemma}\label{lem:poly_totality}
%The following properties hold.
\begin{enumerate}[label=\textnormal{(\alph*)}]
    % \item Every iteration of the main loop of $\ExtendPinpoint$ either terminates the procedure or strictly increases $|\Vext|$. 
    % Hence, every call to $\ExtendPinpoint$ terminates. 
    %dror{The claim is stated and proven before presenting the algorithm.}
    %igor{Yes, sorry, I moved it to the next Section. In this Section we just assume that the procedure is correct, so no need to prove anything about it.}
    \dnsitem Every iteration of the main loop of $\PolynomialAlgo$ either terminates the algorithm or strictly increases $|\Vbase\cup\Vaug|$. Hence, the main loop terminates.
    \dnsitem After the main loop terminates, $\PolynomialAlgo$ returns either a compatible configuration or $\emptyset$. Thus, the algorithm is defined on every input.
\end{enumerate}
\end{lemma}
\begin{proof}
%For Part~(a), an iteration of $\ExtendPinpoint$ selects a vertex $w'$ outside $\Vbase\cup\Vaug\cup\Vext$ and a maximal clique $Q$ containing $w'$. The update $\Vext\gets\Vext\cup Q$ therefore strictly increases $|\Vext|$. After the two $\Fuse$ operations, the procedure first tests whether both extension sets are empty and returns the infeasibility signal in that case. If exactly one extension set is empty, it returns the remaining choice.
%center choice.
%yingli{Why is called the center choice?}
%igor{I think the logic here is that we determine a center of a star, but we return the whole star, so this word probably should be removed}. 
% Otherwise, the next iteration is executed, or the loop ends and the procedure returns $\langle\Vext,\Extu\cup\Extv\rangle$. Since $\Vext\subseteq V$, the procedure terminates after at most $n$ iterations.
%
For Part~(a), consider a main-loop iteration and the selected extension edge $(w,w')$. The vertex $w'$ lies outside $\Vbase\cup\Vaug$. If $|Q\cap\Vbase|\neq 2$, then $w'\in Q$ is added to $\Vbase$. Otherwise, $\ExtendPinpoint$ either returns the infeasibility signal, in which case $\PolynomialAlgo$ terminates, or returns a set $\Vext$ containing $Q$ by Property~\ref{property 1}. In the latter case, $w'$ is added to $\Vbase$ or to $\Vaug$, according to whether $|\Ext|=1$ or $|\Ext|=2$. Thus, every completed iteration strictly increases $|\Vbase\cup\Vaug|$, and there are at most $n-1$ completed iterations.

For Part~(b), if the loop ends with $\Vbase\cup\Vaug\neq V$, the algorithm returns $\emptyset$. Otherwise, it makes finitely many calls to $\TwoSat$, each of which returns either a compatible configuration or $\emptyset$ by \Cref{lem: 2sat property}. The resulting set $\mathcal R$ is tested explicitly: the algorithm returns one of its members when it is nonempty, and returns $\emptyset$ otherwise. Hence, every execution reaches a defined return.
\end{proof}

Combining the three parts of the analysis yields the correctness of the algorithm.

\begin{theorem}
\label[theorem]{thm:poly_correctness}
Algorithm $\PolynomialAlgo$ terminates on every input and returns a realizing tree if and only if one exists.
\end{theorem}
\begin{proof}
Termination follows from \Cref{lem:poly_totality}, and every nonempty output is a realizing tree by \Cref{lem:poly_soundness}. It remains to show that a realizing tree is never rejected. Fix such a tree $T$. By \Cref{lem: tree restriction}, neither an empty $\BASE$ nor the infeasibility signal of $\ExtendPinpoint$ can cause a return during the main loop. When the loop ends, \Cref{lem:graph_connectivity} implies $\Vbase\cup\Vaug=V$, since the instance is realizable. The restriction invariant then supplies a configuration $Y\in\BASE$ and choices $Y_j\in\Twin_j$ such that $T=Y\comp Y_1\comp\cdots\comp Y_t$. By \Cref{lem: 2sat property}, the call $\TwoSat(Y,\AUG)$ returns a compatible configuration. Hence, $\mathcal R\neq\emptyset$, and $\PolynomialAlgo$ returns a realizing tree. Consequently, every return of $\emptyset$, including the both-empty extension case, is safe.
\end{proof}

%%%%%%%%%%%%%%%%%%%%%%%%%%%%%%%%%%%
\section{\ExtendPinpoint Procedure}
\label{sec: aug set}
\begin{algorithm}

\DontPrintSemicolon
$\Vext \gets \pQ$
\label{EP:Step 1}
\\ 
If $\Star^{\pQ}_u$ is compatible then $\Extu \gets \{\Star^{\pQ}_u\}$; Else $\Extu \gets \emptyset$
\\
\label{EP:Step 2}
If $\Star^{\pQ}_v$ is compatible then $\Extv \gets \{\Star^{\pQ}_v\}$; Else $\Extv \gets \emptyset$ \\
\label{EP:Step 3}
\While{$\CC^u \neq \emptyset$ and $\CC^v \neq \emptyset$ and $E_M[\Vext \setminus \{u, v\},  V \setminus  (\Vaug \cup \Vbase \cup \Vext)] \neq \emptyset$}{
    \label{EP:Step 4}
    Choose some arbitrary $(w,w') \in E_M[\Vext \setminus \{u, v\},  V \setminus  (\Vaug \cup \Vbase \cup \Vext)]$
    \label{EP:Step 5}
    \\
    Choose some arbitrary $Q \in MQ(w, w')$
    \label{EP:Step 6}
    \\
    $\Vext \gets \Vext \cup Q$
    \label{EP:Step 7}
    \\
    \mbox{$\Extu \gets \Fuse(\Extu,Q)$}
    \label{EP:Step 8}
     \\
    \mbox{$\Extv \gets \Fuse(\Extv,Q)$}
    \label{EP:Step 9}
   \\
}
\lIf{$\Extu = \emptyset$ and $\Extv = \emptyset$}{
    \textbf{return} $\langle \emptyset,\emptyset\rangle$
}
\label{EP:Step 10}
\lIf{$\Extu = \emptyset$}{
    \textbf{return} $\langle \pQ, \{\Star^{\pQ}_v\} \rangle$
}
\label{EP:Step 11}
\lIf{$\Extv = \emptyset$}{
    \textbf{return} $\langle \pQ, \{\Star^{\pQ}_u\} \rangle$
}
\label{EP:Step 12}
\textbf{return} $\langle \Vext, \Extu \cup \Extv \rangle$ 
\label{EP:Step 13}
\caption{$\ExtendPinpoint(\pQ, \Vbase, \Vaug)$,~~~ where $\pQ \cap \Vbase = \{u, v\}$}
\label{algo: extend and pinpoint}
\end{algorithm}
%%%%%%%%%%%%%%%%%%%%%%%%%%%%%%%%%%
In this section we describe Procedure $\ExtendPinpoint$, whose formal pseudocode is given in \Cref{algo: extend and pinpoint}. Recall that the procedure takes as input a clique $\pQ$ and vertex subsets $\Vbase$ and $\Vaug$, where $|\pQ \cap \Vbase| = 2$. It outputs a vertex set $\Vext$ and a set $\Ext$ of compatible configurations over these vertices satisfying \Cref{lem:extend-and-pinpoint-properties}.

Let $\pQ \cap \Vbase = \{u, v\}$. The procedure maintains two sets of compatible configurations, $\Extu$ and $\Extv$, and a vertex set $\Vext$. The set $\Extu$ (respectively, $\Extv$) contains all possible extensions over $\Vext$ of the configuration $\Star^{\pQ}_u$ (resp., $\Star^{\pQ}_v$). 
The procedure first initializes $\Vext$, $\Extu$ and $\Extv$ (Steps {\ref{EP:Step 1}}--{\ref{EP:Step 3}}). In the trivial case where at least one of the star configurations is not compatible the corresponding extension set is assigned with $\emptyset$. Then the procedure completely skips the main loop and executes the final Steps {\ref{EP:Step 10}}--{\ref{EP:Step 13}}. 
%It first dispenses with the trivial case where at least one of these star configurations is not compatible. 
If only one star is not compatible, then the other star, together with the vertex set $Q$, is returned. If both configurations are not compatible, then the procedure returns the infeasibility signal $\langle\emptyset,\emptyset\rangle$.
Otherwise, it sets $\Vext = \pQ$, $\Extu = \{\Star^{\pQ}_u\}$ and $\Extv = \{\Star^{\pQ}_v\}$.

Analogously to $\ExponentialAlgo$ (\Cref{algo: exp}), in each iteration the procedure checks if there exists some extension edge $(w,w') \in E_M$, where $w \in \Vext \setminus \{u,v\}$ and $w' \in V \setminus(\Vaug \cup \Vbase \cup \Vext)$. If so, then the procedure picks an arbitrary clique $Q \in MQ(w,w')$, adds its vertices to $\Vext$ and extends $\Extu, \Extv$ by all possible stars over $Q$ by applying the $\Fuse$ operation (Steps {\ref{EP:Step 8}} -- {\ref{EP:Step 9}}). 
%At the end of any iteration, if 
Before each iteration it also verifies that $\Extu\neq\emptyset$ and $\Extv\ne\emptyset$. If it is not the case, i.e., 
$\Extu=\emptyset$ or $\Extv=\emptyset$, then the set of possible configurations over $\pQ$ has been successfully pinpointed; the procedure then 
exits the loop, discards the constructed extension sets and terminates. More specifically:

\begin{itemize}
\label{EP: return steps}
\item if both $\Extu = \emptyset$ and $\Extv = \emptyset$, then the procedure returns the infeasibility signal $\langle\emptyset,\emptyset\rangle$;
\item if $\Extv = \emptyset$, then the procedure deduces that the star $\Star^{\pQ}_v$ is irrelevant, and returns the pair $\langle \pQ,\{\Star^{\pQ}_u\}\rangle$; 
\item otherwise, if $\Extu = \emptyset$, then it analogously eliminates $\Star^{\pQ}_u$ and returns the pair $\langle \pQ,\{\Star^{\pQ}_v\}\rangle$.
\end{itemize}

\Cref{lem: aug correctness} implies that the two sets cannot both be empty if there exists a realizing tree $T$ such that $T[\Vbase]$ is compatible. Hence, the infeasibility signal is sound. 
%\Cref{algo: poly} propagates this signal by returning $\emptyset$ immediately.

In the remaining case, where both $\Extu$ and $\Extv$ are non-empty, the situation remains unresolved, and $\ExtendPinpoint$ proceeds to the next iteration. 
This continues as long as an extension edge can be found in $E_M$.
Since $\Vext$ increases in every iteration, eventually there will be no extension edge $(w,w')$ satisfying the conditions of the loop. At this point, if neither $\Star^{\pQ}_v$ nor $\Star^{\pQ}_u$ has been ruled out, the procedure returns $\Vext$ and all remaining extensions $\Extu \cup \Extv$.

At first glance, the greedy process applied by this procedure seems similar to $\ExponentialAlgo$ (\Cref{algo: exp}), and one might expect it to encounter the same exponential growth. However, edges adjacent only to $u$ or only to $v$ inside $\Vext$ are not considered in the main loop, since the anchor vertex $w$ is chosen from $\Vext \setminus\{u,v\}$. Together with the initial restrictions on $\pQ$, this small difference leads to \Cref{lem:extension_boundedness}, which bounds the growth of the extension sets.
%dror{P4 should be mentioned.}
%igor{I do not see how and why, we prove all the properties in the end of this section.}
Let $\Extu_i$, $\Extv_i$, $Q_i$ and $\Vext_i$ be the states of $\Extu$, $\Extv$, $Q$ and $\Vext$, respectively, at the end of iteration $i$ of the 
loop in $\ExtendPinpoint$ (\Cref{algo: extend and pinpoint}). Thus,
$\Extu_0$ (resp. $\Extv_0$) equals $\{\Star^{\pQ}_u\}$ (resp. $\{\Star^{\pQ}_v\}$) if the corresponding star is compatible and $\emptyset$ otherwise,
$\Extu_{i+1} ~=~ \Fuse(\Extu_i,Q_{i+1})$ and $\Extv_{i+1} ~=~ \Fuse(\Extv_i,Q_{i+1})$.

By the definitions, $\Extu$ and $\Extv$ are updated together with $\Vext$ during Steps {\ref{EP:Step 7}}--{\ref{EP:Step 9}} of \Cref{algo: extend and pinpoint}. Moreover, by the definition of $\Fuse$, the sets $\Extu$ and $\Extv$ contain only compatible configurations. We next state these facts formally for later use.

\begin{observation}\label[observation]{obs: extend trivia}
For any iteration $i$ of $\ExtendPinpoint$ (\Cref{algo: extend and pinpoint}), every configuration $Y \in \Extu_i \cup \Extv_i$ is compatible and satisfies $V(Y) = \Vext_i$.
\end{observation}

Together with a simple induction, the definition of $\Fuse$ also implies the following. 
\begin{observation}
\label[observation]{obs:for-proving-P2+P3}
For any iteration $i$ of $\ExtendPinpoint$ (\Cref{algo: extend and pinpoint}), every configuration $Y_u \in \Extu_i$ restricts to $Y_u[\pQ] = \Star^{\pQ}_u$, whereas every $Y_v \in \Extv_i$ restricts to $Y_v[\pQ] = \Star^{\pQ}_v$.
\end{observation}
\begin{proof}
We prove the Observation for $\Extu$; the proof for $\Extv$ is analogous. The definition of $\Extu_0$ implies the induction base. Turning to the induction step, let $Y_u \in \Extu_{i+1} = \Fuse(\Extu_i, Q_{i+1})$. By definition of $\Fuse$ there exist $Y'_u \in \Extu_i$ and $x \in Q_{i+1}$, such that $Y_u = Y'_u \comp \Star^{Q_{i+1}}_x$. By induction hypothesis $Y'_u[\pQ] = \Star^{\pQ}_u$ and thus $\Star^{\pQ}_u \subseteq Y_u[\pQ]$. Since $Y_u$ is compatible by \Cref{obs: extend trivia}, it follows that $Y_u[\pQ] = \Star^{\pQ}_u$, 
as any additional edge of $Y_u$ inside $\pQ$ would join two vertices already connected through $u$ in the tree $Y_u$, closing a cycle.
\end{proof}

Next we prove several lemmas towards proving Lemma \ref{lem:extend-and-pinpoint-properties}.

\begin{lemma}
\label{lem: uv adjacency}
For any iteration $i$ of $\ExtendPinpoint$ (\Cref{algo: extend and pinpoint}), the node $v$ is adjacent only to $u$ in every $Y \in \Extu_i$, and symmetrically, $u$ is adjacent only to $v$ in every $Y \in \Extv_i$.
\end{lemma}
\begin{proof}
We prove the lemma for $\Extu$; the case for $\Extv$ is analogous. The proof is by induction on the iteration $i$ of the loop. Initially, $\Extu_0 = \{\Star^{\pQ}_u\}$ or $\Extu_0 = \emptyset$, so the base case clearly holds. 

% %%%%%%%%%%%%%%%%%%%%%%%%%%%%%%%
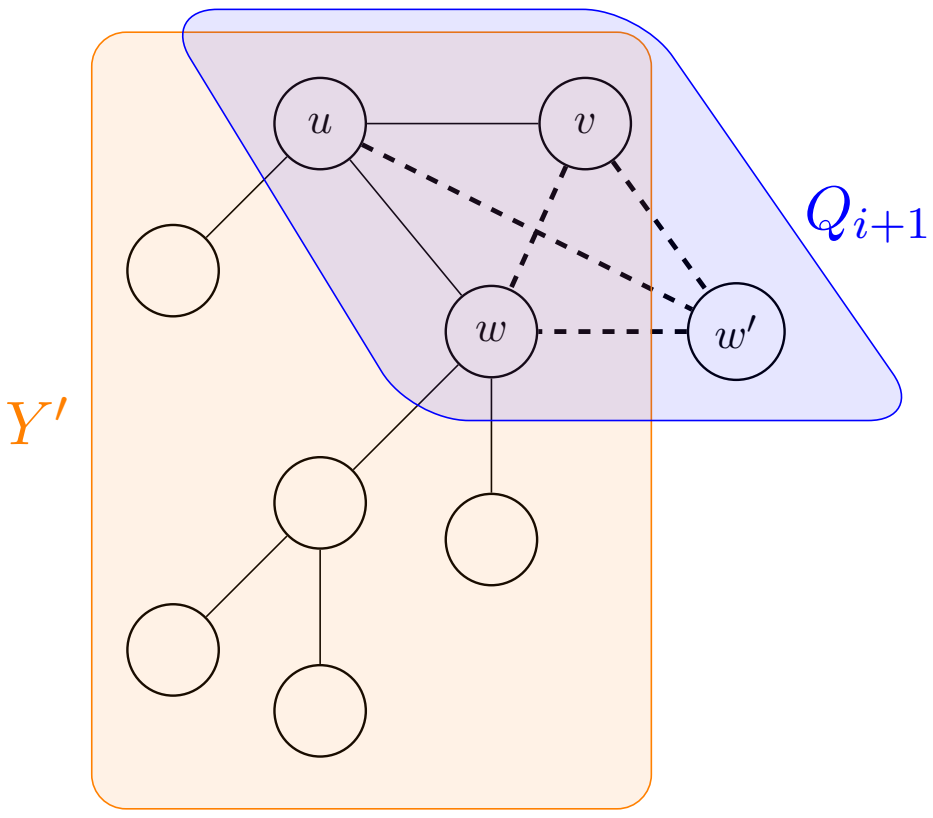
\begin{figure}[ht!]
    \centering
    \resizebox{0.4\textwidth}{!}{
   \begin{tikzpicture}[
    mynode/.style={circle, draw, minimum size=0.8cm, line width=0.6pt},
    ]
        \node[mynode] (u) {$u$};
        
        \node[mynode, right = 1.5cm of u] (v) {$v$};
        
        \node[mynode, below left = 1cm of u] (x1) {};
        
        \node[mynode, below = 2.5cm of u] (x2) {};
        
        \node[mynode, below left = 1cm of x2] (y1) {};
    
        \node[mynode, below = 1cm of x2] (y2) {};
    
        \node[mynode, above right = 1.3cm of x2] (w) {$w$};
    
        \node[mynode, below = 1cm of w] (z1) {};
    
        \node[mynode, right = 1.3cm of w] (w') {$w'$};
        
        \draw[-, opacity=1] (u) -- (v);
        \draw[-, opacity=1] (u) -- (x1);
        \draw[-, opacity=1] (u) -- (w);
        \draw[-, opacity=1] (x2) -- (y1);
        \draw[-, opacity=1] (x2) -- (y2);
        \draw[-, opacity=1] (x2) -- (w);
        \draw[-, opacity=1] (w) -- (z1);
        \draw[-, dashed, line width=1.2pt, opacity=1] (w') -- (w);
        \draw[-, dashed, line width=1.2pt, opacity=1] (v) -- (w);
        \draw[-, dashed, line width=1.2pt, opacity=1] (v) -- (w');
        \draw[-, dashed, line width=1.2pt, opacity=1] (u) -- (w');
    
        \draw [rounded corners=3mm, orange, fill=orange, fill opacity=0.1] (-2, 0.8) -- node [left, midway, scale = 1.4, opacity = 1]  {{$Y'$}} (-2, -6) -- (2.9, -6) -- (2.9, 0.8) -- cycle;
    
        \draw [rounded corners=5mm, blue, fill=blue, fill opacity=0.1] (2.8, 1) -- node [right, midway, scale = 1.4, opacity = 1]  {$Q_{i+1}$} (5.3, -2.6) -- (0.8, -2.6) -- (-1.4, 1) -- cycle;
    \end{tikzpicture}
    }
    \caption{\small\sf \small\sf Illustration to \Cref{lem: uv adjacency}. Dashed lines represent edges of $Q_{i+1}$. The intersection of the red area ($Y'$) and the blue area ($Q_{i+1}$) represents $S$. In the situation shown, compatibility forces the center of the added star to be $u$, so the star introduces no new neighbor of $v$. 
    %More generally, the proof only uses this forced-center conclusion, not uniqueness of every compatible composition.
    }
    %yingli{What is $S$ in the picture? Is $\{u,v,w\}$?}
    %igor{Yes}
    \label{fig:original for claim 4.1}
\end{figure}
%%%%%%%%%%%%%%%%%%%%%%%%%%%%%%%

Assume now that the lemma holds for iteration $i$, and consider iteration
$i+1$. If $\Extu_{i+1}=\emptyset$, then there is nothing to prove. Otherwise,
let $Y\in \Extu_{i+1}$. By the definition of $\Fuse$, there exist
$Y'\in \Extu_i$ and $x\in Q_{i+1}$ such that
\[
        Y = Y'\comp \Star^{Q_{i+1}}_x 
\]
(See \Cref{fig:original for claim 4.1}). Moreover, this composition is compatible. By
\Cref{obs: extend trivia}, $V(Y')=\Vext_i$. By the induction hypothesis,
$v$ is adjacent only to $u$ in $Y'$.
%dror{I would rather avoid a claim within a lemma}
We next show that the star $\Star^{Q_{i+1}}_x$ does not introduce any new neighbor of $v$ (different from $u$), implying the induction.
Let $S = V(Y')\cap Q_{i+1}$ (represented in \Cref{fig:original for claim 4.1} by the intersection of the red and blue regions).
By Steps \ref{EP:Step 5} and \ref{EP:Step 6}, the clique $Q_{i+1}$ contains
a vertex $w\in \Vext_i\setminus\{u,v\}$. Since $V(Y')=\Vext_i$, we have
$w\in S \setminus \{u,v\}$.

If $v\notin Q_{i+1}$, then $\Star^{Q_{i+1}}_x$ has no edge incident to $v$. The induction and the lemma follow. Hence assume that
$v\in Q_{i+1}$. Since $v\in V(Y')$, we have $v\in S$, and therefore
$|S|\ge 2$. Applying \Cref{obs: center in intersection} to the
compatible composition
$Y'\comp \Star^{Q_{i+1}}_x$, we obtain
\begin{equation}
\label{eq:claim-conditions}
x\in S
\qquad\text{and}\qquad
Y'[S] = \Star^{Q_{i+1}}_x[S].
\end{equation}
We first note that $x\ne v$. Indeed, if $x=v$, then the star
$\Star^{Q_{i+1}}_x$ contains the edge $(v,w)$. Since both $v$ and $w$ belong
to $S$, the equality
$Y'[S]=\Star^{Q_{i+1}}_x[S]$ implies that $(v,w)\in E(Y')$, contradicting
the induction hypothesis.

Thus the only edge of $\Star^{Q_{i+1}}_x$ incident to $v$ is $(v,x)$. The two parts of \Cref{eq:claim-conditions} imply that $(v,x)\in E(Y')$. By the induction hypothesis, the only neighbor of $v$ in $Y'$ is $u$, and hence $x=u$,
 implying that necessarily $u\in Q_{i+1}$ and hence $v$'s only edge in $\Star^{Q_{i+1}}_x$ is $(v,u)$. This completes the induction and proves the claim for $\Extu$. The proof for $\Extv$ is identical with the roles of $u$ and $v$ exchanged.
\end{proof}

The following key lemma is the reason why $\ExtendPinpoint$ prevents exponential growth: whenever both $\Extu$ and $\Extv$ are nonempty, they contain exactly one configuration each. 

\begin{lemma} 
\label{lem:extension_boundedness}
For any iteration $i$ of Procedure $\ExtendPinpoint$,
if both $\Extu_i \neq \emptyset$ and $\Extv_i \neq \emptyset$, 
then $|\Extu_i| = |\Extv_i| =1$.
\end{lemma}
\begin{proof}
Consider an arbitrary iteration $i$.
Toward contradiction, assume without loss of generality that $|\Extu_i|\geq2$. Let $Y_u,Y'_u\in\Extu_i$ be distinct, and let $Y_v\in\Extv_i$. By \Cref{lem: different distances}, applied with $p=u$, there exists a vertex $z\in\Vext$ such that $\dist_{Y_u}(u,z)\neq\dist_{Y'_u}(u,z)$. Since both $Y_u$ and $Y'_u$ are compatible and the interval prescribed for $(u,z)$ has width at most one, these distinct integer distances are consecutive, so we may assume without loss of generality that $\dist_{Y_u}(u,z)=d$ and $\dist_{Y'_u}(u,z)=d+1$. The prescribed interval for $(u,z)$ must then be exactly $[d,d+1]$.

By \Cref{lem: uv adjacency}, $v$ is adjacent only to $u$ in $Y'_u$, so $\dist_{Y'_u}(v,z)=d+2$. Moreover, $u$ is adjacent only to $v$ in $Y_v$. Compatibility of $Y_v$ gives $\dist_{Y_v}(u,z)\leq d+1$, and hence
\begin{align*}
    \dist_{Y_v}(v,z)=\dist_{Y_v}(u,z)-1\leq d.
\end{align*}
Thus, the two compatible configurations $Y_v$ and $Y'_u$ assign to the pair $(v,z)$ distances that differ by at least two, which is impossible because the prescribed interval for that pair has width at most one. This contradiction proves the lemma.
\end{proof}

If either $\Extu$ or $\Extv$ is empty at some point, then $\ExtendPinpoint$ exits the loop in Step {\ref{EP:Step 4}}, terminates in Steps {\ref{EP:Step 10}}--{\ref{EP:Step 12}} and returns a pinpointed configuration. Otherwise, \Cref{lem:extension_boundedness} implies that both sets are singletons, bounding the growth.
% In this case, the returned extensions are the \emph{twin configurations} $\Twin = \Extu \cup \Extv$.

The following lemma is analogous to \Cref{lem: exp correctness} 
and its proof is essentially the same.
\begin{lemma}
\label{lem: aug correctness}
For any realizing tree $T$ such that $T[\Vbase]$ is compatible, and any iteration $i$ of Procedure $\ExtendPinpoint$,
$T[\Vext_i] \in \Extu_i \cup \Extv_i$.
\end{lemma}
\begin{proof}
The proof is by induction on the iterations. For the base case $i=0$, since $T[\Vbase]$ is compatible and $\Vbase\cap \pQ = \{u,v\}$, \Cref{obs: center in intersection} implies that $T[\pQ] \in \{\Star^{\pQ}_u, \Star^{\pQ}_v\}$. Since $T[\pQ]$ is compatible by \Cref{obs: star}, definitions of $\Extu_0$ and $\Extv_0$ imply $T[\Vext_0] \in \Extu_0 \cup \Extv_0$.

For the inductive step, consider a realizing tree $T$ and assume that the inductive claim holds for $i$, namely, $T[\Vext_i] \in \Extu_i \cup \Extv_i$. 
By \Cref{obs: star}, $T[Q_{i+1}] = \Star^{Q_{i+1}}_{x}$
for some $x \in Q_{i+1}$. 
Note that there is at least one vertex $w \in \Vext_i \cap Q_{i+1}$ by Steps \ref{EP:Step 5} and \ref{EP:Step 6} of the algorithm, implying that $\Vext_i \cap Q_{i+1} \neq \emptyset$. By \Cref{obs: compatibility of composition}, $T[\Vext_i] \comp \Star^{Q_{i+1}}_{x}$ is compatible and
\begin{align*}
    T[\Vext_{i+1}] ~=~T[\Vext_i \cup Q_{i+1}] ~= ~T[\Vext_i] \comp \Star^{Q_{i+1}}_{x} ~.
\end{align*}
Since by the induction hypothesis $T[\Vext_i] \in \Extu_i \cup \Extv_i$, it follows by Steps \ref{EP:Step 5} and \ref{EP:Step 6} of the procedure that $T[\Vext_{i+1}] \in \Extu_{i+1} \cup \Extv_{i+1}$. The lemma follows.
\end{proof}

\paragraph*{Correctness.}
We finish the section by proving \Cref{lem:extend-and-pinpoint-properties}, summarizing the properties established above.
First, note that the procedure always halts at some point.
\inline Claim: 
Every iteration of the main loop of $\ExtendPinpoint$ either terminates the procedure or strictly increases $|\Vext|$. Hence, every call to $\ExtendPinpoint$ terminates.
\begin{proof}
An iteration of $\ExtendPinpoint$ selects a vertex $w'$ outside $\Vbase\cup\Vaug\cup\Vext$ and a maximal clique $Q$ containing $w'$. The update $\Vext\gets\Vext\cup Q$ therefore strictly increases $|\Vext|$. After the two $\Fuse$ operations, the procedure first tests whether both extension sets are empty and returns the infeasibility signal in that case. If exactly one extension set is empty, it returns the remaining choice.Otherwise, the next iteration is executed, or the loop ends and the procedure returns $\langle\Vext,\Extu\cup\Extv\rangle$. Since $\Vext\subseteq V$, the procedure terminates after at most $n$ iterations.
\end{proof}

\begin{proof}[Proof of \Cref{lem:extend-and-pinpoint-properties}] 
If both extension sets become empty, then the procedure returns the infeasibility signal. 
By \Cref{lem: aug correctness}, this signal certifies that there is no realizing tree $T$ such that $T[\Vbase]$ is compatible. 
Otherwise, we first show that the returned configurations are compatible and cover exactly the returned vertices.
If the procedure halts in Steps \ref{EP:Step 11} -- \ref{EP:Step 12}, then it returns a clique and a star over this clique, 
which is verified to be compatible in Steps \ref{EP:Step 2} -- \ref{EP:Step 3}, so the claim clearly holds. 
If it is not the case, the claim follows from \Cref{obs: extend trivia}.

We now verify the four stated resolution properties for a non-signal return: 
%yingli{What is the non-signal return?}
%igor{Anything besides $\langle \emptyset, \emptyset\rangle$}
\begin{enumerate}[label=\textbf{P.\arabic*}]
    \item If the procedure halts in Steps \ref{EP:Step 11} -- \ref{EP:Step 12}, then the returned vertex set is exactly $\pQ$. If it halts in Step \ref{EP:Step 13}, then $\pQ \subseteq \Vext$, since $\Vext$ starts as $\pQ$ and only increases during the execution.
    \item This follows directly from \Cref{lem: aug correctness} when the procedure returns in Step \ref{EP:Step 13}, and from \Cref{lem: aug correctness} together with \Cref{obs:for-proving-P2+P3} in all other cases.
    \item If either $\Extu$ or $\Extv$ becomes empty during the main loop, then the returned extension set $\Ext$ consists of a single star (see Steps \ref{EP:Step 11} and \ref{EP:Step 12}). Otherwise, the procedure returns the extension set $\Extu \cup \Extv$. We claim that this set has cardinality exactly two. By \Cref{lem:extension_boundedness}, the cardinality is at most $2$, so it remains to prove that it cannot be $1$. Note that the cardinality can be 1 only if $\Extu = \Extv$. By \Cref{obs:for-proving-P2+P3} it is only possible if $\Star^{\pQ}_u = \Star^\pQ_v$. A problematic clique $\pQ$ selected by the main algorithm contains two base vertices and the outside endpoint $w'$, so $|\pQ|\ge3$, thus the sets are different. 
    \item The procedure returns $|\Ext| = 2$ if and only if it reaches Step \ref{EP:Step 13} after the main loop. The main loop terminates in exactly three cases, if $\Extu = \emptyset$, $\Extv = \emptyset$ or $E_M[\Vext \setminus \{u, v\},  V \setminus  (\Vaug \cup \Vbase \cup \Vext)]=\emptyset$. In the first two cases the procedure would terminate in Steps \ref{EP:Step 11} or \ref{EP:Step 12} before reaching Step \ref{EP:Step 13}. Therefore, $E_M[\Vext \setminus \{u, v\},  V \setminus  (\Vaug \cup \Vbase \cup \Vext)]=\emptyset$ implying the property. \qedhere
\end{enumerate}
\end{proof}

%%%%%%%%%%%%%%%%%%%%%%%%%%%%%%%%%%%%%%%%%%%%%%%%%
\section{\TwoSat Procedure}
\label{sec:2sat alg}
%%%%%%%%%%%%%%%%%%%%%%%%%%%%%%%%%%%%%%%%%%

The last step of the algorithm combines $\BASE$ and $\AUG$ after the whole graph $G_M$ has been explored.
The idea is as follows. The set $\AUG$ consists of twins $\Twin_i = \{Y_i, \tilde{Y}_i\}$ for $i = 1, \ldots, t$. Given a configuration $Y \in \BASE$, we want to choose one configuration $Y'_i \in \{Y_i, \tilde{Y}_i\}$ from each twin so that the full composition $\hat{Y} = Y \comp Y'_1 \comp \ldots \comp Y'_t$ is compatible. It turns out that compatibility of $\hat{Y}$ is equivalent to compatibility of $Y \comp Y'_i \comp Y'_j$ for every pair $1\le i\le j\le t$ (see \Cref{lem: compatibility equivalence}). Therefore, the choices $Y'_i \in \{Y_i, \tilde{Y}_i\}$ can be encoded by a $\twosat$ instance that enforces all pairwise compatibility constraints. We now describe Procedure $\TwoSat$ (\Cref{algo: 2sat}) and prove its correctness.

\begin{algorithm}[ht!]
\caption{\bf Procedure $\TwoSat(Y,\AUG)$,~~~ where $\AUG=\{\Twin_1,\ldots, \Twin_t\}$}
\label{algo: 2sat}
\DontPrintSemicolon

\tcc{For any $\Twin_i = \{Y_i, \tilde{Y}_i\}$, the Boolean variable $x_i$ is set to
$x_i=1$ if $Y_i$ is picked and $x_i=0$ if $\tilde{Y}_i$ is picked.}
\ForEach {$1\le i\le j\le t$}{ \label{2SAT: Step 1}
	$C_{11} \gets \TestAug(Y\comp Y_i\comp Y_j)$ \\
	$C_{12} \gets \TestAug(Y\comp Y_i\comp \tilde{Y}_j)$ \\
	$C_{21} \gets \TestAug(Y\comp \tilde{Y}_i\comp Y_j)$ \\
	$C_{22} \gets \TestAug(Y\comp \tilde{Y}_i\comp \tilde{Y}_j)$ \\
    
	$\varphi_{i,j} \gets \varphi(C_{11}, C_{12}, C_{21}, C_{22})$ ~~~
\tcc{According to \Cref{table:phi}.}
}
Construct a 2SAT formula $\Psi ~=~ \bigwedge_{1\le i\le j\le t} ~\varphi_{i,j}$. \\
\If {$\Psi$ has a satisfying truth assignment $f:\{x_1,\ldots,x_t\}\mapsto \{0,1\}$}{
	\lForEach{$1\le i\le t$}{
		$Y'_i \gets
		\begin{cases}
		Y_i,            & f(x_i)=1, \\
		\tilde{Y}_i, & f(x_i)=0.
		%\hbox{otherwise}.
		\end{cases}$ %\\
	}
	{\bf return} $\{Y'\}\leftarrow \{Y \comp  Y'_1\comp \ldots \comp Y'_t \}$
}\lElse{
 	{\bf return} $\emptyset$
}
\end{algorithm}
%%%%%%%%%%%%%%%%

%%%%%%%%%%%%%%%%
\begin{algorithm}[ht!]
\caption{$\TestAug(\hat{Y})$}
\label{algo: test aug}
\DontPrintSemicolon
\lIf{$\hat{Y}$ is compatible}{\textbf{return} 1}
\lElse{\textbf{return} 0}
\end{algorithm}
%%%%%%%%%%%%%%%%%%%%%%%%%%%%%%%%%%

The procedure takes as input $\AUG = \{\Twin_1, \ldots, \Twin_t\}$ and $Y \in \BASE$. It returns a compatible configuration $\hat{Y} = Y \comp Y'_1 \comp \ldots \comp Y'_t$ with $Y'_i \in \Twin_i = \{Y_i, \tilde{Y}_i\}$, if such a configuration exists. To this end, it constructs a $\twosat$ formula $\Psi$ with variables $x_i$ for $i =1,\ldots,t$, where $x_i$ is set to True if $Y'_i = Y_i$ and to False if $Y'_i = \tilde{Y}_i$. For every pair $1\le i\le j\le t$, it adds to $\Psi$ a formula $\varphi_{i,j}$ over the variables $x_i,x_j$, such that $\varphi_{i,j}$ is satisfied if and only if $Y \comp Y'_i \comp Y'_j$ is compatible. For example, if $Y\comp Y_i \comp Y_j$ and $Y\comp \tilde{Y}_i \comp \tilde{Y}_j$ are compatible, whereas $Y\comp \tilde{Y}_i \comp Y_j$ and $Y\comp Y_i \comp \tilde{Y}_j$ are not, then $\varphi_{i,j} = (x_i \vee \bar{x}_j) \wedge (\bar{x}_i \vee x_j)$. If none of the four configurations is compatible, then $\varphi_{i,j}$ is False, making $\Psi$ unsatisfiable.

Procedure $\TestAug$ (\Cref{algo: test aug}), given a configuration $\hat{Y}$, returns $1$ if $\hat{Y}$ is compatible and $0$ otherwise. It considers each pair of indices $1\le i\le j\le t$ one by one and computes the flags
\begin{align*}
    & C_{11} \gets \TestAug(Y\comp Y_i\comp Y_j), \qquad
	   C_{12} \gets \TestAug(Y\comp Y_i\comp \tilde{Y}_j), \\
	& C_{21} \gets \TestAug(Y\comp \tilde{Y}_i\comp Y_j), \qquad
	   C_{22} \gets \TestAug(Y\comp \tilde{Y}_i\comp \tilde{Y}_j),
\end{align*}
and adds a clause $\varphi_{i,j}$ to $\Psi$ according to \Cref{table:phi}.

The diagonal case $i=j$ enforces compatibility of each individual twin choice with the base configuration $Y$: the flags $C_{11}$ and $C_{22}$ test $Y\comp Y_i$ and $Y\comp\widetilde Y_i$, respectively. 
The assignments to $C_{12}$ and $C_{21}$
%The two off-diagonal assignments of the displayed truth table
are inconsistent once the two occurrences of $x_i$ are identified, so they impose no additional choice in this case.

Once $\Psi$ is constructed, it runs a $\twosat$ solver on it. If there is a satisfying truth assignment $f:\{x_1,\ldots,x_t\}\mapsto \{0,1\}$, then for $i = 1, \ldots, t$, it sets
\begin{align*}
    Y'_i \gets
		\begin{cases}
		Y_i,            & f(x_i)=1, \\
		\tilde{Y}_i, & f(x_i)=0,
        \end{cases}
\end{align*}
and returns $\hat{Y} = Y \comp Y'_1 \comp \ldots \comp Y'_t$. 

We next prove the structural lemmas needed to show that $\TwoSat$ satisfies \Cref{lem: 2sat property}.

%%%%%%%%%%%%%%%%
\begin{table}
\centering
$
\begin{array}{||c|c||c|c||}
C_{11} C_{12} C_{21} C_{22} & \varphi				& C_{11} C_{12} C_{21} C_{22} & \varphi \\
\hline
0000 & \text{False}								& 1000 & x_i \wedge x_j \\
0001 & \bar{x}_i \wedge \bar{x}_j					& 1001 & (x_i \vee \bar{x}_j) \wedge (\bar{x}_i \vee x_j)\\
0010 & \bar{x}_i \wedge x_j 						& 1010 & x_j \\
0011 & \bar{x}_i								& 1011 & \bar{x}_i \vee x_j \\
0100 & x_i\wedge \bar{x}_j						& 1100 & x_i \\
0101 & \bar{x}_j								& 1101 & x_i \vee \bar{x}_j \\
0110 & (x_i \vee x_j) \wedge (\bar{x}_i \vee \bar{x}_j)	& 1110 & x_i \vee x_j\\
0111 & \bar{x}_i \vee \bar{x}_j						& 1111 & \text{True}
\end{array}
$
\caption{The formula $\varphi_{i,j}$ according to the four flags $C_{11}, C_{12}, C_{21}, C_{22}$.}
\label{table:phi}
\end{table}

For the next lemma, it is useful to define the intersection of configurations analogously to their composition. For any two configurations $Y_1$ and $Y_2$, define their intersection as the configuration
\begin{align*}
    Y_1 \cap Y_2 = (V(Y_1) \cap V(Y_2), E(Y_1) \cap E(Y_2))~.
\end{align*}

\begin{lemma}\label{lem: tree composition}
Let $Y$ and $Y'$ be two configurations that are trees, sharing at least one vertex. Then $Y \comp Y'$ is a tree if and only if $Y\cap Y'$ is connected.
\end{lemma}
\begin{proof}
($\Rightarrow$):
Suppose that $Y\comp Y'$ is a tree. We prove that $Y\cap Y'$ is connected. If not, then there exist vertices $u,v\in V(Y)\cap V(Y')$ that lie in different connected components of $Y\cap Y'$. Since $Y$ is a tree, there is a unique path $P_Y$ from $u$ to $v$ in $Y$. Similarly, since $Y'$ is a tree, there is a unique path $P_{Y'}$ from $u$ to $v$ in $Y'$. The paths $P_Y$ and $P_{Y'}$ cannot be the same, since a common path would lie in $Y \cap Y'$ joining the two components. Therefore, they form a cycle, contradicting the assumption that
$Y \comp Y'$ is a tree.

\noindent ($\Leftarrow$): Suppose that $Y \cap Y'$ is connected. Since $Y$ and $Y'$ are trees and have at least one common vertex, it follows that $Y\comp Y'$ is connected. It remains to prove that $Y \comp Y'$
has no cycle. Assume toward contradiction that $Y \comp Y'$ contains a cycle $C$. Since $Y$ and $Y'$ are trees, this
cycle cannot be contained entirely in $Y$ or entirely in $Y'$. Therefore, as we go around $C$, there is a nontrivial path $P$ contained in $Y$ whose endpoints lie in $Y\cap Y'$, and which contains at least one edge
not belonging to $Y\cap Y'$. Since $Y\cap Y'$ is connected, there is also a path $P'$ inside $Y\cap Y'$ joining the endpoints of $P$. It follows that $P$ and $P'$ form a cycle in $Y$ contradicting its compatibility.
\end{proof}

\begin{lemma}\label{lem: union of trees}
Let $Y,Y_1,\ldots,Y_t$ be compatible configurations, such that $V(Y_i)\cap V(Y)\neq \emptyset $ for every $i=1,\ldots,t$. Then $Y\comp Y_1\comp \cdots \comp Y_t$
is a tree if and only if $Y\comp Y_i\comp Y_j$ is a tree for every pair $1\le i\le j\le t$.
\end{lemma}

\begin{proof}
($\Rightarrow$): Suppose that $\hat{Y}=Y\comp Y_1\comp \cdots \comp Y_t$ is a tree. For any pair $1\le i\le j\le t$, the graph $Y\comp Y_i\comp Y_j$ is connected. Therefore it is a subtree of the tree $\hat{Y}$ and the lemma in one direction follows.

\noindent ($\Leftarrow$): Suppose that $Y\comp Y_i\comp Y_j$ is a tree for every pair $1\le i\le j\le t$. If $t=0$, then the composition is $Y$ and the claim is immediate. Hence, assume that $t\ge 1$. For each $s=1,\ldots,t$, define $\hat{Y}_s := Y\comp Y_1\comp \cdots \comp Y_s.$ We prove by induction on $s$ that $\hat{Y}_s$ is a tree.

The base case follows by taking $i=j=1$. For the induction step, assume that $\hat{Y}_s$ is a tree for some $s<t$. By \Cref{lem: tree composition}, it suffices to prove that $\hat{Y}_s \cap Y_{s+1}$ is connected. Fix $i\in\{1,\ldots,s\}$. By assumption, both $Y\comp Y_i\comp Y_{s+1}$ and  $Y\comp Y_i$ are trees. Therefore, $(Y\comp Y_i)\cap Y_{s+1}$ is connected by \Cref{lem: tree composition}. Note that
\begin{align*}
    (Y\comp Y_i)\cap Y_{s+1} = (Y\cap Y_{s+1})\comp (Y_i\cap Y_{s+1})
\end{align*}
for every $i=1,\ldots,s$. These connected graphs all contain the common
nonempty vertex set $V(Y)\cap V(Y_{s+1})$ by the assumption. It follows that their composition $\hat{Y}_s \cap Y_{s+1} = \comp_{i=1}^s ((Y \comp Y_i) \cap Y_{s+1})$ is also connected. The induction and the lemma follow.
\end{proof}

Every twin in $\AUG$ contains the two center vertices that belonged to $\Vbase$ when the twin was created. Since $\Vbase$ only increases, every configuration $Y_i\in\Twin_i$ shares at least one vertex with every final base configuration $Y\in\BASE$. Thus, the intersection hypothesis of \Cref{lem: union of trees} is satisfied.

\begin{lemma}\label{lem: compatibility equivalence}
Let $\hat{Y} = Y \comp Y_1 \comp \ldots \comp Y_t$ with $Y \in \BASE$ and $Y_i \in \Twin_i$, where $\Twin_i \in \AUG$ for $i=1,\ldots,t$. Then $\hat{Y}$ is compatible if and only if $Y \comp Y_i \comp Y_j$ is compatible for every $1\le i\le j\le t$.
\end{lemma}
\begin{proof}
If $t=0$, then $\hat{Y}=Y$, which is compatible, and there are no pairwise conditions to verify. Hence, assume that $t\ge 1$. First, assume that $\hat{Y}$ is compatible and take any $1\le i\le j\le t$. By \Cref{lem: union of trees}, $Y \comp Y_i \comp Y_j$ is a tree. Since $Y \comp Y_i \comp Y_j$ is a subtree of the compatible configuration $\hat{Y}$, it is compatible.

Now assume that $Y \comp Y_i \comp Y_j$ is compatible for every $1\le i\le j\le t$. By \Cref{lem: union of trees}, $\hat{Y}$ is a tree. For every $u, v \in V(\hat{Y})$, there exist indices $i,j\in\{1,\ldots,t\}$ such that $u \in V(Y \comp Y_i)$ and $v \in V(Y \comp Y_j)$; by exchanging the indices if necessary, assume that $i\le j$. The graph $Y\comp Y_i\comp Y_j$ is connected and is a subgraph of the tree $\hat{Y}$. Hence, it contains the unique path between $u$ and $v$ in $\hat{Y}$. Thus, $\dist_{\hat{Y}}(u, v) = \dist_{Y \comp Y_i \comp Y_j}(u,v)$, and $\hat{Y}$ is compatible.
\end{proof}
\Cref{lem: 2sat property} now follows from the construction of $\Psi$ and \Cref{lem: compatibility equivalence}.
%%%%%%%%%%%%%%%%%%%%%%%%%%%%%%%%%%%%%%%%%%%%%%
\section{Complexity analysis}
\label{sec:complexity}

In this section we show that Procedures $\ExtendPinpoint$ (\Cref{algo: extend and pinpoint}) and $\TwoSat$ (\Cref{algo: 2sat}) and the main procedure $\PolynomialAlgo$ (\Cref{algo: poly}) run in polynomial time. Together with \Cref{thm:poly_correctness}, this establishes that $\TrangeRtwo$ is polynomial.

\paragraph*{Representation and computational model.}
All graphs and configurations are represented by adjacency lists whose vertices and neighbors are ordered by their labels. 
Integer comparisons are treated as constant-time operations. 
%
%For deduplication, a configuration is converted to a canonical encoding of length $O(n^2)$, 
%consisting of its vertex-incidence vector followed by its upper-triangular adjacency vector.
%dror{What do you mean by deduplication?? Was this written by an AI?}
%A batch of $k$ configurations is deduplicated 
%by radix-sorting these encodings and deleting consecutive equal encodings, 
%in $O(kn^2)$ time, which is proportional to their total encoding length.
%dror{I don't understand how radix-sort is used here}
%igor{Since edges are sorted we can enumerate them. 
%Associate with each configuration a $\binom{n}{2}$-bit number, 
%where $i$-th bit is one if the corresponding edge is present. 
%For a list of $k$ $\binom{n}{2}$-bit numbers radix sort works in time $O(k\binom{n}{2})$.}
%dror{I agree with what you wrote, but I don't see the relevance. I'm probably missing something simple, but I'm lost.}
%igor{I separated the relevant claim into a Lemma {\ref{lem: combine configurations}}, check if it makes sense now.}
%
An extension edge can be found by scanning the relevant adjacency lists in $O(n^2)$ time. Given an edge $(w,w')$, an arbitrary maximal clique containing it is found greedily: the vertices are scanned once, and a vertex is added when it is adjacent to every current clique vertex. Using a temporary marking array for each scanned adjacency list, this takes $O(n^2)$ time. Forming, encoding, and checking equality of one candidate configuration each take $O(n^2)$ time. Thus, none of these primitive operations exceeds the bounds charged below to the batch that invokes it.

\begin{lemma}
\label{lem: compatibility time}
Determining if a configuration is compatible takes $O(|V(Y)|^2)$ time.
\end{lemma}
\begin{proof}
Recall that a configuration $Y$ is compatible if it is a tree satisfying the distance constraints of \Cref{eq:dist-constraints}. 
Verifying that $Y$ is connected and that $|E(Y)|=|V(Y)|-1$ takes $O(|V(Y)|+|E(Y)|)$ time, 
which is at most $O(|V(Y)|^2)$ for an arbitrary adjacency-list configuration. 
If $Y$ is a tree, then its distance matrix can be found in $O(|V(Y)|^2)$ time by applying BFS to every vertex. 
Finally, given a distance matrix, \Cref{eq:dist-constraints} can be verified in $O(|V(Y)|^2)$ time.
\end{proof}

\begin{lemma}
\label{lem: combine configurations}
Let $S$ and $S'$ be two sets of connected configurations in $G_M$
on common vertex sets $\cV$ and $\cV'$, respectively.
Then the set
\[
\CC = \{ \text{compatible}~Y \comp Y' \mid Y \in S,~ Y' \in S'\}
\]
can be determined in $O(|S||S'|n^2)$ time.
In particular, $\Fuse(\CC,Q)$ takes $O(|\CC||Q|n^2)$ time
for any set $\CC$ of compatible configurations on a common
vertex set and a clique $Q$.
\end{lemma}
\begin{proof}
We first show that distinct pairs of configurations in $S \times S'$
cannot yield the same compatible configuration.
Let $Z = Y \comp Y'$ be a compatible configuration,
where $Y \in S$ and $Y' \in S'$.
We claim that
\[
Y = Z[\cV] \qquad \text{and} \qquad Y' = Z[\cV'].
\]
Indeed, clearly $Y \subseteq Z[\cV]$.
Since $Y$ is connected, any additional edge in $Z[\cV]$
would join two vertices already connected by a path in $Y$,
thus closing a cycle in $Z$ and contradicting its compatibility.
Hence, $Y = Z[\cV]$, and analogously $Y' = Z[\cV']$.
It follows that the pair $(Y,Y')$ is uniquely determined by $Z$.

Therefore, it suffices to consider every pair $(Y,Y') \in S \times S'$
and add $Y \comp Y'$ to $\CC$ if it is compatible.
The composition of two configurations can be computed in $O(n^2)$ time
by merging their ordered adjacency lists, and its compatibility
can be verified in $O(n^2)$ time by \Cref{lem: compatibility time}.
The claimed running time follows.
\end{proof}
\begin{lemma}
\label{lem: extend and pinpoint complexity}
Procedure $\ExtendPinpoint$ 
%(\Cref{algo: extend and pinpoint})
runs in $O(n^4)$ time, where $n$ is the number of vertices.
\end{lemma}
\begin{proof}
In each iteration of the main loop, $\Vext$ is extended by at least one vertex $w'$, so the number of iterations is bounded by $n$. By \Cref{lem:extension_boundedness}, the sets $\Extu$ and $\Extv$ are singletons whenever they both are non-empty. Hence, the $\Fuse$ operations in Steps \ref{EP:Step 8} and \ref{EP:Step 9} take $O(n^3)$ time by \Cref{lem: combine configurations} (there are up to $n$ configurations over $Q$). If either $\Extu$ or $\Extv$ is empty, then the main loop terminates and the entire procedure halts in Step \ref{EP:Step 10}, \ref{EP:Step 11} or \ref{EP:Step 12}. The $O(n^2)$ time needed to find the next extension edge and a corresponding maximal clique is dominated by the cost of the $\Fuse$ operations. The lemma follows.
\end{proof}
\begin{lemma}\label{lem: 2sat complexity}
Procedure $\TwoSat$ runs in $O(n^2\,|\AUG|^2)$ time.
\end{lemma}
\begin{proof}
The loop starting in Step \ref{2SAT: Step 1} takes $|\AUG|(|\AUG|+1)/2=O(|\AUG|^2)$ iterations, and every iteration takes $O(n^2)$ time by \Cref{lem: compatibility time}. 
After the loop, the $\twosat$ instance $\Psi$ has $O(|\AUG|^2)$ constraints and can be resolved in $O(|\AUG|^2)$ time, see \cite{EIS76, aspvall1979linear}. 
The lemma follows.  
\end{proof}

\begin{theorem}\label[theorem]{thm:poly_running_time}
Algorithm $\PolynomialAlgo$ runs in time $O(n^6)$, where $n$ is the number of vertices.
\end{theorem}
\begin{proof}
We first claim that $|\Vbase \cup \Vaug|$ increases in every iteration of the main loop. Indeed, at the beginning of each iteration, the algorithm considers a new vertex $w'$ outside $\Vaug \cup \Vbase$ and a maximal clique $Q \in MQ(w,w')$ containing it. If $|Q \cap \Vbase| \neq 2$, then $Q$, and in particular $w'$, is added to $\Vbase$. Otherwise, $Q$ is contained in $\Vext$ by Property \ref{property 1}, and $\Vext$ is added either to $\Vbase$ in Step \ref{TR:Step 12} or to $\Vaug$ in Step \ref{TR:Step 15}.

It follows that the number of iterations is bounded by $n$. Therefore, \Cref{lem: CC growth} implies that the number of configurations in $\BASE$ is bounded by $n^2$. A call to $\Fuse(\BASE,Q)$ takes at most $O(|\BASE|\,|Q|\, n^2)=O(n^5)$ time by Lemma \ref{lem: combine configurations}. The number of pairs of configurations in $\AUG$ is bounded by the number of calls to $\ExtendPinpoint$, which is at most the number of iterations of the main loop. Moreover, each call to $\ExtendPinpoint$ takes $O(n^4)$ time by \Cref{lem: extend and pinpoint complexity}. Outside calls to $\Fuse$, scanning for extension edges, greedily constructing the selected maximal cliques, and checking the failure conditions require at most $O(n^3)$ time per main-loop iteration and are therefore dominated by the preceding bounds. Overall, the main loop takes $O(n^6)$ time.
    
Since both $|\AUG|= O(n)$ and $|\BASE| = O(n^2)$, combining them after the loop also takes time $O(n^6)$ by \Cref{lem: 2sat complexity}. The theorem follows.
\end{proof}

Combining the correctness \Cref{thm:poly_correctness} and the running-time \Cref{thm:poly_running_time} gives our main result.

\begin{theorem}
\label[theorem]{thm:two_range_realization}
The $\TrangeRtwo$ problem can be solved in $O(n^6)$ time.
\end{theorem}

This bound is not optimal; in fact, a faster algorithm can be developed by fine-tuning some of the procedures. We preferred to omit these complicating elements in favor of a clearer presentation. 
%The main goal of this paper is merely to demonstrate that the problem is tractable, so some optimizations were omitted for the sake of clarity.

\section*{AI Disclosure}
The results of this paper were established prior to the AI age. During the preparation of the manuscript, the authors used
ChatGPT and Claude to help verify the mathematical arguments and improve the exposition. ChatGPT was also used to simplify several proofs, in particular those of Lemmas~\ref{lem: uv adjacency}, \ref{lem: tree composition}, \ref{lem: union of trees}, and~\ref{lem: combine configurations}. The interactive demonstration of the algorithm~\cite{Demo26}
was also developed through iterative interaction with ChatGPT. As the preparation of the manuscript spanned several years, different versions of both tools were used.

%%%%%%%%%%%%%%%%%%%%%%%%%%%%%%%%%%%%%

\iffalse %%%%% Removed
\section{Conclusion}
%
%dror{This section is redundant.}
%
This paper establishes an $O(n^6)$-time algorithm for distance 2-range realization by unweighted trees. The main structural ingredient is the treatment of a problematic clique that meets the current base in exactly two anchor vertices. Extending the two possible centers either eliminates one alternative or leaves one feasible extension for each center; in the latter case, this bounded two-way ambiguity can be deferred as a twin without causing exponential growth. The deferred choices are subsequently reduced to pairwise compatibility constraints. The role of $2$-SAT is only to resolve these remaining binary choices: its linear-time solution is standard; the new ingredient used here is the structural reduction that exposes a bounded family of pairwise-checkable choices.
%dror{I would merge this paragraph with its counterpart in the intro}

An interactive demo of the algorithm can be found online in~{\cite{Demo26}}.
\fi %%%%% end removed

%%%%%%%%%%%%%%%%%%%%%%%%%%%%%%%%%%%%%%%%%%%%%%%%
\bibliographystyle{abbrv}
\bibliography{dist-realizations}
%%%%%%%%%%%%%%%%%%%%%%%%%%%%%%%%%%%%%%%%%%%%%%%%

\end{document}